\documentclass[preprint,12pt,numbers]{elsarticle}

\usepackage{amsmath,amssymb}
\usepackage{booktabs}
\usepackage{array}
\usepackage{siunitx}
\usepackage{xcolor}
\usepackage{hyperref}
\usepackage{placeins}
\hypersetup{hidelinks,hypertexnames=false}


\journal{Journal of Fluids and Structures}

\newcommand{\vect}[1]{\boldsymbol{#1}}
\newcommand{\mat}[1]{\mathbf{#1}}

\begin{document}

\begin{frontmatter}

\title{Predicting the aerodynamic damping error of staggered fluid--structure coupling in turbomachinery aeroelasticity}

\author[inst1]{Guorong Gao}

\author[inst2]{Siying Zhou}

\author[inst2]{Rui Wang}

\author[inst2]{Hui Xu}

\author[inst2]{\texorpdfstring{Feng Wang\corref{cor1}}{Feng Wang}}
\ead{feng.wang@sjtu.edu.cn}
\cortext[cor1]{Corresponding author}

\affiliation[inst1]{organization={Aero Engine Corporation of China},
            city={Shanghai},
            country={People's Republic of China}}

\affiliation[inst2]{organization={School of Aeronautics and Astronautics, Shanghai Jiao Tong University},
            addressline={800 Dongchuan Road},
            postcode={200240},
            city={Shanghai},
            country={People's Republic of China}}

\begin{abstract}
Due to high blade-to-air density ratios, loosely coupled fluid--structure calculations of turbomachinery are generally numerically stable. However, their staggered form introduces a one-step phase lag between the fluid load and the motion, and the resulting damping error in blade rows has rarely been quantified. This paper extends the energy analysis of Piperno and Farhat to blade-row coupling, derives the error in closed form, and isolates it in coupled calculations by comparing blade-motion and fluid-work damping. Asymptotically, the relative damping error is $-(2\pi/N)\cot\varphi$ for $N$ steps per cycle and a force leading the motion by $\varphi$. A load predictor reduces this error to second order, and a modal corrector removes this lag. The model is verified on the 10th and 11th Standard Configurations and Rotor~67. From prescribed-motion calculations, the model predicts the staggered error to within \SI{0.8}{\percent} of the aerodynamic damping and, near flutter, the signed damping shift to within \SI{0.5}{\percent}. Without structural damping, staggered coupling reverses the predicted stability when the phase lag $2\pi/N$ shifts the force phase across $0^\circ$ or $180^\circ$, masking compressor and turbine flutter and producing spurious turbine flutter. Staggered coupling also lowers the compressor resonant amplitude by \SI{11}{\percent} and raises the turbine's by \SI{13}{\percent}, so uncorrected staggered results are not reliably conservative. The model can predict these changes before any coupled calculation is run. Guidelines are given for the number of steps per cycle that keeps the staggered and predictor errors within a prescribed tolerance.  The modal corrector needs no such limit and adds negligible cost.
\end{abstract}

\begin{keyword}
Fluid--structure interaction \sep partitioned coupling \sep aerodynamic damping \sep flutter \sep forced response \sep modal reduction
\end{keyword}

\end{frontmatter}

\section{Introduction}

Flutter and forced response are major constraints in the design of turbomachinery blades~\citep{Srinivasan1997}.  The mechanical damping of the blades is usually small~\citep{Cumpsty2004}, so the aerodynamic damping largely determines whether a blade flutters and how strongly it responds at resonance.  A mode flutters when its aerodynamic damping is negative and exceeds the mechanical damping~\citep{Marshall1996,Casoni2021}.  Near resonance, the aerodynamic damping limits the vibration amplitude~\citep{MoffattHe2005} and hence the alternating stress, which must remain below the high-cycle-fatigue limit of the blade material~\citep{Nicholas1999,Wu2024}.  An error in the computed aerodynamic damping can therefore lead directly to a wrong stability prediction or a wrong fatigue margin.

In design, the aerodynamic damping is usually obtained from decoupled analyses~\citep{Verdon1993,Casoni2021}.  A decoupled analysis prescribes the mode shape and the frequency of the blade motion.  It then computes, in the time or the frequency domain, the aerodynamic work per cycle and the phase of the unsteady force relative to the motion~\citep{He2010,HallThomasClark2002,HeNing1998,WangDiMare2019,Wu2024}.  Coupled time-domain calculations solve the flow and the structure together on a moving mesh.  They are needed when the frequency is not known in advance, or when the aerodynamic response is strongly nonlinear, as with oscillating shocks, flow separation or passage choking~\citep{CarstensBelz2001,Ji2024}.  Coupled methods with modal structural models have been developed for fans~\citep{Vahdati1996,Dugeai2018}, compressors~\citep{Debrabandere2012} and turbines~\citep{SaymaVahdatiImregun2000K}. Comprehensive reviews can be found in Marshall and Imregun~\citep{Marshall1996} and Casoni and Benini~\citep{Casoni2021}.

Coupled calculations are either strongly or loosely coupled.  A strongly coupled solver iterates between the flow and the structure within each time step.  It either repeats the flow solution in an outer loop~\citep{Dugeai2018} or updates the structure and the mesh within the pseudo-time iterations of dual time stepping~\citep{AlonsoJameson1994,GanImZha2017}.  Strong coupling removes the phase lag between the load and the motion, and it is required when the added mass of the fluid is comparable to the structural mass~\citep{Causin2005,Forster2007}.  Its cost, however, is additional flow solutions or repeated mesh motion.  A loosely coupled solver exchanges data between the flow and the structure only once per time step, as in the partially integrated approach of Marshall and Imregun~\citep{Marshall1996} and the work of Sayma et al.~\citep{Sayma1998,Sayma2000}.  

In the conventional \emph{staggered} scheme, the structure is advanced with the aerodynamic force of the previous step.  The structure therefore receives the computed aerodynamic force one time step late, which shifts the phase of the applied load relative to the blade displacement.  Loose coupling is cost effective and is still routinely used in industry~\citep{SaymaVahdatiImregun2000K,Debrabandere2012}. However, a loosely coupled calculation can remain stable yet predict an inaccurate damping.  For a low-pressure turbine rotor, for example, Freimuth et al.~\citep{Freimuth2025} obtained a higher damping with implicit coupling than with explicit coupling at the same time step.

The energy error of loose coupling has been studied for model problems, aircraft configurations and a compressor cascade.  Piperno and Farhat~\citep{PipernoFarhat2001} derived the artificial energy that staggered procedures introduce, for several structural predictors and arrangements of the time levels.  For harmonic motion, the leading part of this artificial energy comes from the load component in phase with the displacement.  This load component can add positive or negative artificial damping, as Piperno and Farhat showed for panels and wings.  Piperno~\citep{Piperno1996} analysed and compensated the numerical damping of staggered coupling for a one-dimensional piston problem.  Giles~\citep{Giles1997}, motivated by turbomachinery flutter, studied a similar problem and showed that a flutter prediction depends on how accurately the coupling preserves the phase of the aerodynamic force.  Leyland et al.~\citep{Leyland2000} showed that the time lag of staggered algorithms introduces non-physical energy transfer, and compared staggered and strongly coupled schemes for an aeroelastic airfoil and a 20-blade compressor cascade vibrating in torsion.  Coupling algorithms that reduce the energy error have also been proposed~\citep{LesoinneFarhat1998,FarhatVanderZeeGeuzaine2006,FarhatLesoinne2000}.

These studies explain the mechanism of the energy error.  However, they do not establish the magnitude and sign of the resulting damping error in a given blade-row calculation, or the number of time steps per cycle required to keep this error within a prescribed tolerance.  To the authors' knowledge, this damping error has not been related systematically to the force phase of blade-row modes, and no method is available to estimate the error and its effect on flutter and forced-response predictions before a coupled calculation is run.  A quantification for blade rows is needed for three reasons.  First, the force phase depends on the mode, the vibration frequency and the interblade phase angle (IBPA).  The same one-step lag can therefore increase the damping at one IBPA and decrease it at another.  Second, flutter and forced-response predictions are sensitive to small damping errors.  Flutter is assessed near neutral stability, where a small shift in damping can reverse the predicted sign, and the resonant amplitude is inversely proportional to the damping.  Third, prescribed-motion analyses are routine in blade design, so the force phase is usually known before any coupled calculation is run.  If the dependence of the coupling error on the force phase were known, the error could be estimated in advance.

This paper quantifies the coupling error of a modal aeroelastic solver for three loosely coupled schemes: the staggered scheme, a predictor that extrapolates the aerodynamic load linearly, analogous to the structural predictors of earlier studies~\citep{Piperno1995,FelippaParkFarhat2001}, and a modal corrector that repeats the structural step with the new force~\citep{Edwards1983,BiedronThomas2009}.  Building on the energy analysis of Piperno and Farhat~\citep{PipernoFarhat2001}, the paper derives the damping error of the three schemes in closed form.  The predictor reduces this error to second order in the time step, and the corrector removes the one-step load lag.  In coupled calculations, the error is isolated by comparing the damping inferred from the blade motion with that obtained from the fluid work.  The analysis is verified on the 10th and 11th Standard Configurations, a compressor and a turbine cascade, and on NASA Rotor~67.  The paper then shows that the one-step lag can mask flutter, produce spurious flutter and alter the resonant amplitude.  The damping error and the change in resonant amplitude are both predicted from prescribed-motion calculations before any coupled calculation is run.  Finally, the paper derives the number of time steps per cycle that each scheme requires to keep the damping error within a prescribed tolerance.

Section~\ref{sec:method} describes the solver and the coupling schemes, and Section~\ref{sec:pairing} analyses the damping error of the coupling schemes.  Section~\ref{sec:results} presents the test cases and the coupled results.  Section~\ref{sec:discussion} considers the implications for coupled blade-row calculations and the applicability and extensions of the model, and Section~\ref{sec:conclusions} concludes the paper.

\section{Numerical method}
\label{sec:method}

\subsection{Computational Framework}

The computation in this paper is performed with the in-house CFD solver VECLYS developed by Wang~\citep{Wang2013}. It solves the Favre-averaged Navier-Stokes equations  using a cell-centered finite volume scheme on unstructured grids. It uses a second-order spatial reconstruction and the second-order backward difference (BDF2) in physical time. Roe's approximate Riemann solver~\citep{Roe1981} is used to compute the inviscid fluxes.  Flow gradients are calculated using weighted least-squares gradients and Venkatakrishnan's limiter~\citep{Venkatakrishnan1995} for second-order face reconstruction.  For viscous calculations, the solver uses Wilcox's $k$--$\omega$ turbulence model~\citep{Wilcox1988} with automatic wall treatment based on the local $y^+$. The code has been validated extensively in turbomachinery flows~\citep{WangCarnevale2017,CarnevaleWangDiMare2017}. 

\subsection{Governing Equations}
\label{sec:flow}

The unsteady Favre-averaged compressible Navier--Stokes equations in arbitrary Lagrangian--Eulerian (ALE) form reads:
\begin{equation}
  \begin{gathered}
  \frac{d}{dt}\int_{\mathcal{D}(t)}\vect{U}\,dV
  +\oint_{\Gamma(t)}\left(\vect{F}^{\mathrm{ALE}}-\vect{F}^{v}\right)\cdot\vect{n}\,dA
  =\int_{\mathcal{D}(t)}\vect{S}\,dV,
  \\
  \vect{F}^{\mathrm{ALE}}\cdot\vect{n}=\vect{F}^{c}\cdot\vect{n}-\vect{U}\,(\vect{u}_g\cdot\vect{n}).
  \end{gathered}
  \label{eq:ale}
\end{equation}
Equation~\eqref{eq:ale} balances mass, momentum, and total energy in a control volume $\mathcal{D}(t)$ that moves with the mesh.  Its boundary $\Gamma(t)$ moves with the local grid velocity $\vect{u}_g$ and has outward unit normal $\vect{n}$.  The state vector $\vect{U}=[\rho,\rho\vect{u},\rho E]^{T}$ contains the mass, momentum, and total energy per unit volume.  The vectors $\vect{F}^{c}$ and $\vect{F}^{v}$ denote the convective and viscous fluxes, respectively.  The term $\vect{U}(\vect{u}_g\cdot\vect{n})$ accounts for the motion of the control-volume boundary, so that the convective flux is evaluated with the velocity relative to the moving face. %

For rotor calculations, the solver expresses the absolute momentum $\rho\vect{u}$ in a frame rotating about the $x$-axis.  The angular velocity is $\vect{\Omega}=-\Omega_r\vect{e}_1$, where $\vect{e}_1$ is the unit vector in the positive $x$-direction.  In this formulation, rotation contributes only to the momentum equation, giving $\vect{S}=[0,-\rho\,\vect{\Omega}\times\vect{u},0]^{T}$.  For the stationary cascades, $\vect{S}=\vect{0}$.  The turbulence transport equations use the same ALE form.

The solver treats air as a calorically perfect gas with $R=\SI{287}{J.kg^{-1}.K^{-1}}$ and $\gamma=1.4$.  The molecular viscosity $\mu=\SI{1.85e-5}{Pa.s}$ and thermal conductivity \SI{2.624e-2}{W.m^{-1}.K^{-1}} are constant.  The molecular and turbulent Prandtl numbers are 0.71 and 1, respectively.

The spatial residual of cell $c$ is the sum of the numerical fluxes through its faces $b$, with the convective flux taken in the ALE form of Eq.~\eqref{eq:ale}, minus the source term,
\begin{equation}
  \vect{R}_c(\vect{U},\vect{x})=
  \sum_{b\in\partial c}A_b
  \left(\widehat{\vect{F}}_{b}^{\mathrm{ALE}}-\widehat{\vect{F}}_{b}^{v}\right)
  -V_c\vect{S}_c,
  \label{eq:spatial-residual}
\end{equation}
where $\vect{x}$ denotes the mesh coordinates, $A_b$ the face area and $V_c$ the cell volume.

At each physical time step $\Delta t$, the solver holds the new mesh $\vect{x}^{n+1}$ fixed and updates the flow in pseudo-time steps of size $\Delta\tau$.  The update combines the spatial residual $\vect{R}_c$ on the new mesh, the second-order backward difference (BDF2) in physical time, and a correction for the change in cell volume,
\begin{equation}
  \frac{V_c^{n+1}}{\Delta\tau}\delta_\tau\vect{U}_c^{n+1,k}=-\vect{R}_c^{n+1,k+1}-\frac{V_c^{n+1}}{\Delta t}\left(\tfrac{3}{2}\vect{U}_c^{n+1,k+1}-2\vect{U}_c^n+\tfrac{1}{2}\vect{U}_c^{n-1}\right)+\vect{S}_{V,c}^{n+1,k+1},
  \label{eq:dual-time}
\end{equation}
where $\delta_\tau\vect{U}_c^{n+1,k}=\vect{U}_c^{n+1,k+1}-\vect{U}_c^{n+1,k}$ is the change in flow state at pseudo-time iteration $k$.  The volume correction is
\begin{equation}
  \vect{S}_{V,c}^{n+1,k+1}=-\frac{V_c^{n+1}-V_c^n}{\Delta t}\left(\tfrac{3}{2}\vect{U}_c^{n+1,k+1}-\tfrac{1}{2}\vect{U}_c^{n-1}\right).
  \label{eq:volume-source}
\end{equation}
At each pseudo-time iteration, the solver updates the residual and uses a fixed number of matrix-free Jacobi sweeps to compute an approximate Newton correction.  Both damping measures of a coupled calculation (Section~\ref{sec:measurement}) use the same flow solution, so any geometric-conservation error affects the coupling error only through the computed force phase, which the model takes from each calculation.

\subsection{Mesh motion}

The fluid mesh is moved once per physical step, before the pseudo-time iterations.  The displacement of the wet boundary is propagated into the domain by inverse-distance-weighted Jacobi smoothing,
\begin{equation}
  \vect{d}_j^{(\ell+1)}
  =(1-\lambda)\vect{d}_j^{(\ell)}
  +\lambda\frac{\sum_{k\in\mathcal{N}_j}w_{jk}\vect{d}_k^{(\ell)}}{\sum_{k\in\mathcal{N}_j}w_{jk}},
  \qquad
  w_{jk}=\left\lVert\vect{x}_k-\vect{x}_j\right\rVert^{-p},
  \label{eq:mesh-smoothing}
\end{equation}
where $\mathcal{N}_j$ is the set of nodes connected to interior node $j$, $\vect{x}$ are the current deformed coordinates, $\lambda=1/2$, and $p=1.2$.  Each step performs 200--300 sweeps, starting from a linear extrapolation of the two previous displacement increments.  The grid velocity follows from the displacement increment over the step,
\begin{equation}
  \vect{u}_{g,j}^{n+1}
  =(-\Omega_r\vect{e}_1)\times\vect{x}_j^{n+1}
  +\frac{\Delta\vect{x}_j^{n+1}}{\Delta t}.
  \label{eq:grid-velocity}
\end{equation}

\subsection{Modal Structural model}
\label{sec:structure}

The blade displacement is approximated by $\vect{d}_s(t)\approx\sum_{i=1}^{N_m}\vect{\phi}_i q_i(t)$, where $\vect{\phi}_i$ is the shape of mode $i$ and $q_i$ its generalized coordinate~\citep{CraigKurdila2006}.  Each mode satisfies
\begin{equation}
  m_i\ddot{q}_i+c_i\dot{q}_i+K_iq_i=f_i(t),
  \qquad
  K_i=m_i\omega_i^2,\quad c_i=2\zeta_i m_i\omega_i,
  \label{eq:modal-eom}
\end{equation}
where $m_i=\vect{\phi}_i^{T}\mat{M}\vect{\phi}_i$ is the modal mass, $\mat{M}$ the structural mass matrix, $\omega_i$ the natural angular frequency and $\zeta_i$ the structural damping ratio.  The normalization of $\vect{\phi}_i$ is arbitrary, because rescaling the mode shape changes $q_i$, $f_i$, $m_i$ and $K_i$ but not the physical motion or the damping ratio.  The modal load $f_i$ applied to the structure is the generalized aerodynamic force $Q_i^a$ of Eq.~\eqref{eq:force-projection}, as transferred by the coupling scheme (Section~\ref{sec:coupled-step}), plus any external forcing.

The structure advances with the fluid time step $\Delta t$ using Newmark's average-acceleration method ($\beta=1/4$, $\gamma=1/2$)~\citep{Newmark1959}.  The modal energy $E_i=\tfrac{1}{2}m_i\dot{q}_i^2+\tfrac{1}{2}K_iq_i^2$ satisfies the discrete work balance
\begin{equation}
  E_i^{n+1}-E_i^n=\tfrac{1}{2}\left(f_i^n+f_i^{n+1}\right)\left(q_i^{n+1}-q_i^n\right)-\tfrac{1}{4}c_i\Delta t\left(\dot{q}_i^n+\dot{q}_i^{n+1}\right)^2.
  \label{eq:newmark-energy}
\end{equation}
For zero structural damping, the energy change equals the mean of the two endpoint loads times the displacement increment.  This identity can be used to isolate the damping error due to load transfer.

\subsection{Load and motion transfer}

The solver evaluates the blade mode shapes at each fluid surface node using the shape functions of the nearest structural face~\citep{Farhat1998}.  It then averages the nodal values on each fluid face $b$ to obtain the local mode shape $\vect{\phi}_{ib}^{\mathrm{face}}$ for mode $i$.  At each time step, the solver projects the pressure force on each face onto this local mode shape and sums the contributions to obtain the generalized aerodynamic force
\begin{equation}
  Q_i^{a} =
  -\sum_{b\in\Gamma_{\mathrm{fsi}}}
  p_b A_b\,\vect{n}_b\cdot\vect{\phi}_{ib}^{\mathrm{face}},
  \label{eq:force-projection}
\end{equation}
where $p_b$ and $A_b$ are the pressure and area of face $b$, and $\vect{n}_b$ points from the solid into the fluid.  The projection neglects wall shear because shear work is small compared with pressure work~\citep{Berthold2024}.  

The structural solver returns the modal coordinates of the mesh, $q_{i,\mathrm{mesh}}^{n+1}$, which Section~\ref{sec:coupled-step} specifies for each coupling scheme.  The fluid solver uses the same nodal mode shapes to reconstruct the displacement of surface node $j$,
\begin{equation}
  \vect{d}_j^{n+1}=\sum_{i=1}^{N_m}\vect{\phi}_{ij}^{\mathrm{node}}q_{i,\mathrm{mesh}}^{n+1},
  \label{eq:motion-reconstruct}
\end{equation}
and moves the mesh by the displacement increment.  For prescribed vibrations, the imposed motion supplies $q_i$.  Aerodynamic damping is determined from the work done by the pressure load $Q_i^a$ over one vibration cycle, as in the cascade experiments of Vogt and Fransson~\citep{VogtFransson2007}.

\subsection{Staggered coupling, load prediction and modal correction}
\label{sec:coupled-step}

\begin{figure}[t]
  \centering
  \includegraphics[width=\linewidth]{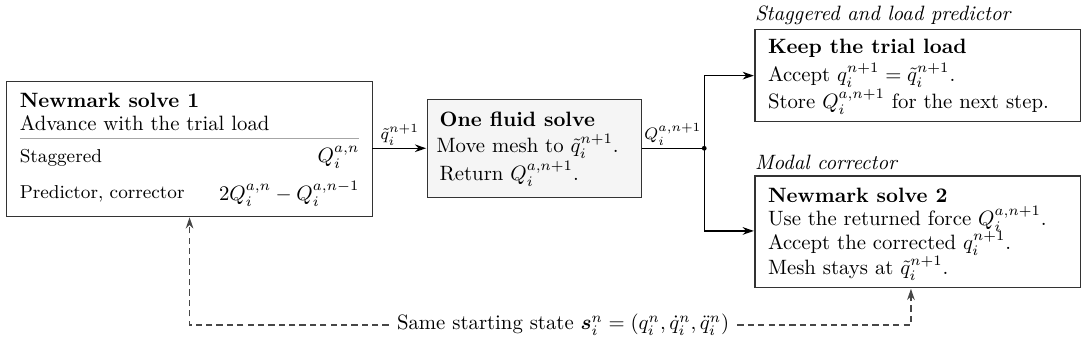}
  \caption{One physical time step for mode $i$.  Solid arrows: transfer of the trial displacement $\tilde{q}_i^{n+1}$ and the generalized aerodynamic force $Q_i^{a,n+1}$.  Dashed arrows: both Newmark solves of the modal corrector start from the same state $\vect{s}_i^n$.}
  \label{fig:coupled-step}
\end{figure}

In a loosely coupled scheme, the structure advances before the fluid can supply the aerodynamic force at $t^{n+1}$.  Starting from the modal displacement, velocity and acceleration $\vect{s}_i^n=(q_i^n,\dot q_i^n,\ddot q_i^n)$, Newmark uses a trial load to predict the displacement $\tilde{q}_i^{n+1}$.  The fluid solver moves the mesh to this position and solves the flow once per step to obtain the generalized aerodynamic force $Q_i^{a,n+1}$ (Eq.~\eqref{eq:force-projection}). Three loosely coupled schemes are considered: the staggered scheme, the load predictor and the modal corrector.  They differ in the load used to complete the structural step (Fig.~\ref{fig:coupled-step}).

In the \emph{staggered scheme}, the structure advances with the last available fluid force,
\begin{equation}
  f_i^{n+1}=Q_i^{a,n},
  \label{eq:load-staggered}
\end{equation}
and accepts the resulting displacement, $q_i^{n+1}=\tilde{q}_i^{n+1}$.  Because it needs only one force sample, this scheme is also used on the first step after a start or restart.  The one-step lag between the applied load and the fluid force can change the work done over a vibration cycle and hence the predicted damping.

The \emph{load predictor} uses the same single Newmark solve but estimates the end-of-step force by linear extrapolation,
\begin{equation}
  f_i^{n+1}=2Q_i^{a,n}-Q_i^{a,n-1}.
  \label{eq:load-predictor}
\end{equation}
The structure accepts the displacement obtained with this estimate and uses $Q_i^{a,n+1}$ in the next prediction.  For harmonic motion, the resulting load-transfer error in damping is second order in the time step, whereas the staggered error is generally first order.

The \emph{modal corrector} also starts with the extrapolated load of Eq.~\eqref{eq:load-predictor}.  Once the fluid returns $Q_i^{a,n+1}$, the structural solver restores $\vect{s}_i^n$ and repeats the Newmark step with the current fluid force,
\begin{equation}
  f_i^{n+1}=Q_i^{a,n+1}.
  \label{eq:load-corrector}
\end{equation}
The second modal solve removes the load lag from the structural work in Eq.~\eqref{eq:newmark-energy}.  The structure accepts the corrected displacement $q_i^{n+1}$, while the fluid mesh stays at the trial position $\tilde{q}_i^{n+1}$ until the next step.

\begin{samepage}
\smallskip
The aerodynamic work $W_i^n$ is therefore computed from the modal coordinate of the mesh, $q_{i,\mathrm{mesh}}$, whose end-of-step value is $\tilde{q}_i^{n+1}$ for all three schemes.  The trapezoidal rule gives
\begin{equation}
  W_i^{n}=\tfrac{1}{2}\left(Q_i^{a,n}+Q_i^{a,n+1}\right)\left(q_{i,\mathrm{mesh}}^{n+1}-q_{i,\mathrm{mesh}}^{n}\right).
  \label{eq:aero-work}
\end{equation}
\end{samepage}

\section{Harmonic analysis of the coupling-induced damping error}
\label{sec:pairing}

The aerodynamic damping follows from the work done by the fluid force over one vibration cycle.  A delay in transferring the force shifts its phase relative to the blade velocity and so changes this work.  Depending on the force phase, the delay raises or lowers the predicted damping, and so overstates or understates the flutter margin.  Near flutter, where energy input and dissipation nearly balance, even a small change can reverse the predicted stability.  Section~\ref{sec:measurement} uses free decays to define two damping measures that isolate the coupling error in a coupled calculation.  Section~\ref{sec:transfer} describes each coupling scheme by its effect on the transferred force, and Section~\ref{sec:harmonic-error} derives the resulting damping error in closed form.  Sections~\ref{sec:shift} and~\ref{sec:forced-theory} give its effect on flutter and on forced response.

\subsection{Evaluation of  the coupling-induced damping error}
\label{sec:measurement}

In a prescribed-motion calculation, the transferred load does not affect the motion, so no coupling error arises.  In a free decay, the transferred load is the only external force on the blade, so the decay exposes the coupling error.  The blade is released with an initial modal velocity and vibrates at its aeroelastic frequency, which the aerodynamic stiffness can shift from the structural frequency.  The harmonic analysis of Sections~\ref{sec:transfer}--\ref{sec:shift} applies at this frequency.  Without structural damping, the change in modal energy $E_i$ equals the work of the load applied to the blade (Eq.~\eqref{eq:newmark-energy}).  The damping $\zeta_s$ inferred from this energy change therefore includes any error introduced by the load transfer.  The aerodynamic damping $\zeta_a$ is obtained, as in a prescribed-motion calculation, from the work $W_i^n$ of the computed fluid force on the moving mesh (Eq.~\eqref{eq:aero-work}).  Over the same $n_c$ vibration cycles from $t_0$ to $t_1$, with mean modal energy $\bar E$,
\begin{equation}
  \zeta_a=-\frac{\sum_n\sum_i W_i^{n}}{4\pi n_c\bar{E}},
  \qquad
  \zeta_s=-\frac{\sum_iE_i(t_1)-\sum_iE_i(t_0)}{4\pi n_c\bar{E}}.
  \label{eq:measured-damping}
\end{equation}
A positive $\zeta_s$ indicates that the computed blade motion decays, and a positive $\zeta_a$ that the computed fluid force removes energy from the blade, so only $\zeta_s$ states whether the coupled calculation predicts decay or growth.  The two ratios coincide when the applied load and the computed fluid force transfer the same net energy, and their difference $\zeta_s-\zeta_a$ is the coupling-induced damping shift.  For $\zeta_a\ne0$, the relative damping error is
\begin{equation}
  \varepsilon_\zeta=\frac{\zeta_s-\zeta_a}{\zeta_a}=\frac{\zeta_s}{\zeta_a}-1 .
  \label{eq:relative-error}
\end{equation}

\subsection{Transfer function of the coupling schemes}
\label{sec:transfer}

When the aerodynamic force opposes the blade motion, it removes energy from the vibration.  When it acts in the direction of motion, it adds energy.  A delay in applying the force changes when it assists or opposes the motion and can therefore change the predicted damping.

For mode $i$ vibrating at angular frequency $\omega$, take $t=0$ at maximum modal displacement.  The displacement and generalized aerodynamic force can then be written as
\begin{equation}
  q_i(t)=|\hat q|\cos(\omega t), \qquad
  Q_i^a(t)=|\hat Q|\cos(\omega t+\varphi),
  \label{eq:harmonic-motion}
\end{equation}
where $\hat q$ is the complex amplitude of the modal displacement $q_i(t)$ and $\hat Q$ is the complex amplitude of the generalized aerodynamic force $Q_i^a(t)$ acting on that mode.  The phase of the force relative to the displacement is
\begin{equation}
  \varphi=\arg\left(\hat Q/\hat q\right),
  \label{eq:force-phase}
\end{equation}
which is positive when the force leads the displacement.  Expanding the force as $Q_i^a=|\hat Q|\cos\varphi\cos\omega t-|\hat Q|\sin\varphi\sin\omega t$ separates a component in phase with the displacement from one in phase with the velocity $\dot q_i=-\omega|\hat q|\sin\omega t$.  Over a full cycle, the first component does no net work, and the cycle work comes entirely from the second,
\begin{equation}
  W_a=\int_0^{2\pi/\omega} Q_i^a(t)\,\dot q_i(t)\,\mathrm{d}t
     =\pi|\hat q||\hat Q|\sin\varphi .
  \label{eq:harmonic-work}
\end{equation}
With modal energy $E=\tfrac12 K_i|\hat q|^2$, the corresponding aerodynamic damping is
\begin{equation}
  \zeta_a=-\frac{W_a}{4\pi E}=-\frac{|\hat{Q}|\sin\varphi}{2K_i|\hat{q}|}.
  \label{eq:aero-damping}
\end{equation}

For harmonic motion, the effect of a coupling scheme on the force transferred to mode $i$ is characterized by the transfer function
\begin{equation}
  H = \frac{\hat f}{\hat Q},
  \label{eq:transfer-function}
\end{equation}
where $\hat f$ is the complex amplitude of the load $f_i(t)$ applied in the structural step, and $\hat Q$ is the complex amplitude of the fluid force $Q_i^a(t)$.  The magnitude $|H|$ is the amplitude ratio of the applied load to the fluid force, and $\arg H$ is the phase shift between them.  With $N$ time steps per vibration cycle, a one-step delay introduces a phase lag $\theta=\omega\Delta t=2\pi/N$, so that the delayed force has the complex amplitude $e^{-\mathrm{i}\theta}\hat Q$.  Here $\omega$ is the vibration frequency, which can differ from the structural frequency because of aerodynamic stiffness (Section~\ref{sec:torsion-flutter}).  The staggered scheme applies the fluid force of the previous step, the load predictor extrapolates linearly from the fluid forces of the two preceding steps, and the modal corrector applies the fluid force of the current step (Eqs.~\eqref{eq:load-staggered}--\eqref{eq:load-corrector}).  Substituting a harmonic fluid force into these loads gives the transfer functions (\ref{app:transfer} and Fig.~\ref{fig:sign-rule}(a))
\begin{equation}
  H_{\mathrm{stag}}=e^{-\mathrm{i}\theta},
  \qquad
  H_{\mathrm{pred}}=2e^{-\mathrm{i}\theta}-e^{-2\mathrm{i}\theta},
  \qquad
  H_{\mathrm{corr}}=1.
  \label{eq:coupling-filter}
\end{equation}

\subsection{Damping error of the coupling schemes}
\label{sec:harmonic-error}

To isolate the effect of the coupling scheme on the damping, the three schemes are applied to the same harmonic fluid force and blade motion.  Over each time step, the Newmark scheme evaluates the work of the applied load as the mean of the endpoint loads multiplied by the increment in modal displacement (Eq.~\eqref{eq:newmark-energy}).  Summation over the $N$ steps of one vibration cycle gives the discrete work of the applied load,
\begin{equation}
  \begin{aligned}
    W_d(H)
      &= \sum_{n=0}^{N-1} \frac{f_i^n+f_i^{n+1}}{2}
         \left(q_i^{n+1}-q_i^n\right) \\
      &= \pi |\hat q|\,|\hat f|\sin\varphi_f\,S(\theta),
         \qquad S(\theta)=\frac{\sin\theta}{\theta},
  \end{aligned}
  \label{eq:discrete-cycle-work}
\end{equation}
where the load amplitude $|\hat f|$ and the load phase $\varphi_f$, measured relative to the modal displacement, follow from Eq.~\eqref{eq:transfer-function} as
\begin{equation}
  |\hat f|=|H||\hat Q|,
  \qquad
  \varphi_f=\varphi+\arg H.
  \label{eq:load-phase}
\end{equation}
The load phase $\varphi_f$ thus consists of two contributions.  The force phase $\varphi$ is physical: it is set by the aerodynamic response of the flow to the blade motion and depends on the mode, the vibration frequency and the IBPA.  The phase shift $\arg H$, in contrast, is numerical and arises solely from the coupling scheme.  The product $|\hat f|\sin\varphi_f$ is the signed amplitude of the load component in phase with blade velocity.  A positive value indicates that the blade gains energy over the cycle, and a negative value that it loses energy.  The factor $S(\theta)$ arises from the trapezoidal evaluation of the work over each time step (\ref{app:work-factor}).  Because $S(\theta)$ is the same for all three schemes, it cancels in the damping error derived below.

\begin{figure}[htbp]
  \centering
  \includegraphics{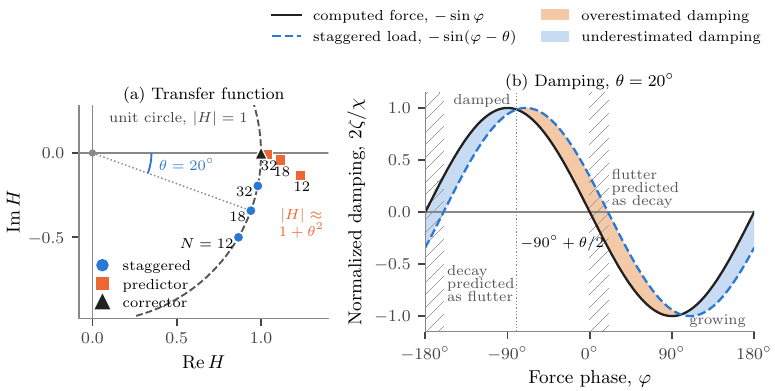}
  \caption{(a) Transfer functions of the three schemes (Eq.~\eqref{eq:coupling-filter}).  (b) Normalized damping of the fluid force (solid) and of the staggered load (dashed) at $\theta=20^\circ$, exaggerated for clarity.  Orange and blue: overestimated and underestimated damping.  Hatched: reversal intervals of Eq.~\eqref{eq:masked-window}.}
  \label{fig:sign-rule}
\end{figure}

To quantify the coupling error, the work of the applied load, $W_d(H)$, is compared with the work that the computed fluid force does on the same motion.  Because the applied load equals the computed fluid force when $H=1$, this reference work is $W_d(1)$.  The modal energy in Eq.~\eqref{eq:measured-damping} and the factor $S(\theta)$ therefore cancel in the ratio of the damping measures.  The relative error of Eq.~\eqref{eq:relative-error} therefore becomes
\begin{equation}
  \varepsilon_\zeta
  =\frac{W_d(H)}{W_d(1)}-1
  =\frac{|H|\sin\varphi_f}{\sin\varphi}-1.
  \label{eq:damping-error}
\end{equation}
In Eq.~\eqref{eq:damping-error}, $\zeta_s$ is the damping predicted by the coupled calculation, and $\zeta_a$ is the damping provided by the computed fluid force.  A coupling scheme is therefore said to overestimate the damping when $\zeta_s>\zeta_a$, so that the computed blade motion decays faster, or grows more slowly, than the fluid force implies, and to underestimate it when $\zeta_s<\zeta_a$.  Overestimated damping is unconservative, because the calculation then predicts a more stable blade than the fluid force implies.
Substituting the transfer functions of Eq.~\eqref{eq:coupling-filter} into Eq.~\eqref{eq:damping-error} and expanding for small $\theta$ at fixed $\varphi$ (\ref{app:error-schemes}) gives
\begin{equation}
  \varepsilon_\zeta^{\mathrm{stag}}=-\theta\cot\varphi+O(\theta^2),
  \qquad
  \varepsilon_\zeta^{\mathrm{pred}}=\theta^2+O(\theta^3),
  \qquad
  \varepsilon_\zeta^{\mathrm{corr}}=0.
  \label{eq:error-leading}
\end{equation}
The staggered error is first order because the one-step lag shifts the load phase to $\varphi-\theta$, so that the force component in phase with the displacement does work over the cycle.  To leading order, this error has the sign of $-\cot\varphi$: staggered coupling overestimates the damping when the force lags the displacement by less than a quarter cycle ($-90^\circ<\varphi<0^\circ$) and underestimates it when the lag exceeds a quarter cycle ($-180^\circ<\varphi<-90^\circ$), with the exact crossover at $\varphi=-90^\circ+\theta/2$, where the load phases before and after the lag, $\varphi$ and $\varphi-\theta$, lie symmetrically about $-90^\circ$, so that the applied load and the fluid force do the same work (\ref{app:error-schemes} and Fig.~\ref{fig:sign-rule}(b)).  The predictor error is second order because the extrapolation enlarges the force amplitude by a factor of about $1+\theta^2$ but shifts its phase only by $O(\theta^3)$.  The corrector applies the current fluid force exactly, and its mesh, which follows the predicted displacement, differs from the corrected position by only $O(\theta^4)$ of the vibration amplitude (\ref{app:corrector-gap}).

Equation~\eqref{eq:damping-error} contains neither the modal mass nor the structural stiffness.  These quantities enter only through the vibration frequency, which sets $\theta$ for a given time step.  When the aerodynamic stiffness is small relative to the structural stiffness, the vibration frequency remains close to the structural frequency, and the error then depends only on the coupling scheme, the force phase and the number of time steps per cycle.  When the force is nearly in phase or in antiphase with the displacement, however, $W_d(1)$ approaches zero, so that even a small damping shift produces a large relative error.  Near neutral stability, Section~\ref{sec:shift} therefore measures the error as an absolute damping shift.

\subsection{Effect of load lag on flutter prediction}
\label{sec:shift}

A blade vibration grows when its total damping is negative and decays when it is positive.  Near a flutter boundary, the sign of the predicted damping is therefore more important than its magnitude, and staggered coupling can reverse this sign.  Structural damping is usually small for turbomachinery blades~\citep{Cumpsty2004} and is therefore neglected in the derivation below.  Without structural damping, the total damping equals the aerodynamic damping, and the sign of the cycle work alone determines whether the vibration grows or decays.  The final paragraph of this section shows that structural damping moves the flutter boundaries but leaves the width of each reversal interval unchanged.  By Eqs.~\eqref{eq:discrete-cycle-work} and~\eqref{eq:load-phase}, the cycle work of the computed fluid force and that of the staggered load satisfy
\begin{equation}
  W_d(1)\propto\sin\varphi,
  \qquad
  W_d(H_{\mathrm{stag}})\propto\sin(\varphi-\theta),
  \label{eq:work-sign}
\end{equation}
where $\theta=2\pi/N$ is the phase delay of one time step.  The two expressions have opposite signs when the delay carries the load phase across $0^\circ$ or $-180^\circ$, that is, in the hatched bands of Fig.~\ref{fig:sign-rule}(b):
\begin{equation}
  \begin{aligned}
    0<\varphi&<\theta
      &&\text{(flutter predicted as decay)},\\
    -180^\circ<\varphi&<-180^\circ+\theta
      &&\text{(decay predicted as flutter)}.
  \end{aligned}
  \label{eq:masked-window}
\end{equation}
In the first interval, the fluid supplies energy to the blade but the staggered load removes it, so a fluttering mode is predicted to decay.  In the second interval, the reverse occurs: a stable mode is predicted to flutter.  For example, at 64 steps per cycle the delay is $5.625^\circ$.  A fluid force that leads the displacement by $3^\circ$ supplies energy to the blade, whereas the staggered load lags the displacement by $2.6^\circ$ and removes energy, so the calculation predicts decay.  At this resolution, the load predictor narrows each interval from $5.625^\circ$ to about $0.05^\circ$ (\ref{app:shift-dimensional}), and the modal corrector eliminates both intervals.

Outside these intervals, the predicted sign is correct, but the damping is still shifted.  Near neutral stability, this shift is better described in absolute terms than by the relative error of Eq.~\eqref{eq:damping-error}.  For harmonic motion at the natural frequency, Eq.~\eqref{eq:aero-damping} gives the damping of the computed fluid force, and the same expression with $\sin\varphi$ replaced by $|H|\sin\varphi_f$ (Eq.~\eqref{eq:load-phase}) gives that of the applied load.  Each damping ratio depends on the amplitude of the aerodynamic force relative to that of the elastic restoring force,
\begin{equation}
  \chi=\frac{|\hat Q|}{K_i|\hat q|},
  \label{eq:chi}
\end{equation}
where $K_i|\hat q|$ is the elastic restoring force of the mode at the vibration amplitude $|\hat q|$.  In terms of $\chi$, the two damping ratios become
\begin{equation}
  \zeta_a=-\frac{\chi}{2}\sin\varphi,
  \qquad
  \zeta_s=-\frac{\chi}{2}|H|\sin\varphi_f.
  \label{eq:damping-chi}
\end{equation}
Subtracting $\zeta_a$ from $\zeta_s$ and normalizing by $\chi/2$ gives the normalized damping shift
\begin{equation}
  \delta=\frac{2(\zeta_s-\zeta_a)}{\chi}=\sin\varphi-|H|\sin\varphi_f .
  \label{eq:shift-general}
\end{equation}
Here, $\chi/2$ is the largest aerodynamic damping that a force of this amplitude can produce at any phase.  Unlike $\zeta_a$, this scale is independent of the force phase.  Comparison with Eq.~\eqref{eq:damping-error} gives $\varepsilon_\zeta=-\delta/\sin\varphi$.  The relative error therefore diverges at neutral stability, where $\sin\varphi$ and $\zeta_a$ pass through zero, whereas $\delta$ remains bounded and can be compared between cases on both sides of the flutter boundary.  In the coupled calculations, the discrete work sum gives $\delta_d=S(\theta)\delta$ (\ref{app:shift-dimensional}).

Evaluating Eq.~\eqref{eq:shift-general} for the staggered scheme and the load predictor gives
\begin{equation}
  \begin{aligned}
    \delta_{\mathrm{stag}}
      &= 2\sin(\theta/2)\cos(\varphi-\theta/2),\\
    \delta_{\mathrm{pred}}
      &= -4\sin^2(\theta/2)\sin(\varphi-\theta),
  \end{aligned}
  \label{eq:shift-exact}
\end{equation}
as derived in \ref{app:shift-dimensional}.  The staggered shift increases the damping when $\cos(\varphi-\theta/2)>0$, that is, approximately when the force component in phase with the displacement is positive, and decreases it otherwise.  This component reaches its maximum near neutral stability, where the force is nearly in phase or in antiphase with the displacement.  The shift is therefore largest where the sign of the damping is most sensitive.  The predictor shift is smaller than the staggered shift by a factor of order $\theta$, except near quadrature, where the first-order staggered shift vanishes.

Structural damping changes the location of the reversal intervals but not their width.  With structural damping $\zeta_i$, the mode flutters only when the fluid supplies more energy per cycle than the structure dissipates, that is, when $\chi\sin\varphi>2r\zeta_i$, where $r=\omega/\omega_i$ is the ratio of the vibration and structural frequencies (\ref{app:masked-damping}).  The flutter range therefore narrows from $0^\circ<\varphi<180^\circ$ to $\varphi_c<\varphi<180^\circ-\varphi_c$, where $\sin\varphi_c=2r\zeta_i/\chi$.  Staggered coupling still delays the load phase by $\theta$ and therefore shifts both boundaries by $\theta$.  Provided that $\theta$ is smaller than the flutter range, each reversal interval keeps the width $\theta$.  The damping band that can be masked, in contrast, scales with $\chi$ (\ref{app:masked-damping}).

\subsection{Effect on resonant forced response}
\label{sec:forced-theory}

Consider a stable, lightly damped mode driven by the same excitation $F\cos\omega t$ for every coupling scheme.  The scheme changes only the aerodynamic load induced by the blade motion.  The component of this load in phase with the velocity changes the work per cycle and hence the peak amplitude, and the component in phase with the displacement changes the restoring force and hence the peak frequency.

Near resonance, the excitation frequency is close to the natural frequency, where the inertial and restoring forces cancel, and the excitation is nearly in phase with the blade velocity.  At a steady amplitude, the work supplied by the excitation per cycle equals the work removed by damping.  The excitation supplies approximately $\pi F|\hat q|$, and, by the work-based definition of damping in Eq.~\eqref{eq:aero-damping}, the structural and aerodynamic damping together remove $4\pi(\zeta_i+\zeta)E$, with $E=\tfrac12K_i|\hat q|^2$.  Here, $\zeta_i$ is the structural damping ratio and $\zeta$ the aerodynamic damping ratio.  This balance gives
\begin{equation}
  \pi F|\hat q|\simeq2\pi(\zeta_i+\zeta)K_i|\hat q|^2,
  \qquad\text{so that}\qquad
  |\hat q|\simeq\frac{F}{2K_i(\zeta_i+\zeta)}.
  \label{eq:resonant-balance}
\end{equation}
When the structural damping is small relative to the aerodynamic damping, the aerodynamic damping largely determines the resonant amplitude.  In a coupled calculation, the aerodynamic damping is that of the applied load, $\zeta_s$, whereas the reference value is that of the computed fluid force, $\zeta_a$.  For equal stiffness and structural damping, the ratio of the corresponding resonant displacement amplitudes, $|\hat q_s|$ and $|\hat q_a|$, is
\begin{equation}
 \frac{|\hat q_s|}{|\hat q_a|}
 \simeq\frac{\zeta_a+\zeta_i}{\zeta_s+\zeta_i}
 =\frac{1}{1+\varepsilon_\zeta\zeta_a/(\zeta_a+\zeta_i)},
 \label{eq:resonant-amplitude-ratio}
\end{equation}
which reduces to $1/(1+\varepsilon_\zeta)$ in the absence of structural damping.  A calculation that overestimates the damping therefore underestimates the peak response and is unconservative with respect to high-cycle fatigue, whereas one that underestimates the damping overestimates the peak response.

The coupling scheme also shifts the resonance frequency.  For harmonic motion, $q_i=|\hat q|\cos\omega t$ and $\dot q_i=-\omega|\hat q|\sin\omega t$, so that the applied load, $f_i=|\hat f|\cos(\omega t+\varphi_f)$, can be expanded as in Section~\ref{sec:transfer}:
\begin{equation}
  f_i=|\hat f|\cos\varphi_f\cos\omega t-|\hat f|\sin\varphi_f\sin\omega t
     =\frac{|\hat f|}{|\hat q|}\cos\varphi_f\,q_i+\frac{|\hat f|}{\omega|\hat q|}\sin\varphi_f\,\dot q_i .
  \label{eq:load-expansion}
\end{equation}
The first term is proportional to the displacement and acts as an aerodynamic stiffness, and the second term is proportional to the velocity and determines the damping in Eq.~\eqref{eq:resonant-balance}.  Moving the first term from the right-hand side of Eq.~\eqref{eq:modal-eom} to the left gives the effective stiffness and, for a lightly damped mode, the resonance condition
\begin{equation}
  K_{\mathrm{eff}}=K_i-\frac{|\hat f|}{|\hat q|}\cos\varphi_f,
  \qquad m_i\omega_{\mathrm{res}}^2\simeq K_{\mathrm{eff}},
  \label{eq:resonant-effective-stiffness}
\end{equation}
where $\omega_{\mathrm{res}}$ is the angular frequency of the resonance peak.  A load directed along the deflection ($\cos\varphi_f>0$) thus lowers the effective stiffness, and a load directed towards equilibrium raises it.  Because the one-step delay rotates the load phase by $-\theta$, staggered coupling raises the effective stiffness of every damped mode, except those within $\theta/2$ of antiphase, and moves the predicted resonance slightly upwards (Section~\ref{sec:forced}).  For the load predictor, the leading error is an amplitude error of order $\theta^2$, so the resonance shift is of second order.

Both the amplitude change and the frequency shift can be predicted from a prescribed-motion calculation.  Such a calculation provides the aerodynamic influence coefficient $\mathcal A=\hat Q/\hat q$, which is here assumed to be constant over the forcing band.  The coupling scheme transforms the fluid force $\mathcal A\hat q$ into the applied load $\hat{f} = H\mathcal A\hat q$.  For an excitation $F\cos\omega t$ and zero structural damping, as in the forced calculations of Section~\ref{sec:forced}, the harmonic solution of Eq.~\eqref{eq:modal-eom} is then
\begin{equation}
  \hat{q}=\frac{F}{K_i-m_i\omega^2-H\mathcal{A}}.
  \label{eq:forced-prediction}
\end{equation}
Equation~\eqref{eq:forced-prediction} separates the aerodynamics from the numerics: $\mathcal A$ describes the response of the flow to the blade motion, and $H$ describes the coupling scheme.  A single prescribed-motion calculation therefore predicts the forced response of each coupling scheme without a coupled calculation.  The denominator of Eq.~\eqref{eq:forced-prediction} also contains both effects discussed above.  Since $H\mathcal A=\hat f/\hat q=(|\hat f|/|\hat q|)\,e^{\mathrm{i}\varphi_f}$, the real part of $H\mathcal A$, $(|\hat f|/|\hat q|)\cos\varphi_f$, is the aerodynamic stiffness of Eq.~\eqref{eq:load-expansion}, which shifts the resonance through $K_{\mathrm{eff}}=K_i-\mathrm{Re}(H\mathcal A)$ (Eq.~\eqref{eq:resonant-effective-stiffness}).  The imaginary part, $(|\hat f|/|\hat q|)\sin\varphi_f$, gives the damping of the applied load, $\zeta_s=-\mathrm{Im}(H\mathcal A)/(2K_i)$ (Eq.~\eqref{eq:damping-chi}), which sets the peak amplitude through Eq.~\eqref{eq:resonant-amplitude-ratio}.  Evaluating Eq.~\eqref{eq:forced-prediction} across the forcing band gives the curves compared with the coupled calculations in Fig.~\ref{fig:coupling-forced}.

\section{Case Studies}
\label{sec:results}

This section quantifies the coupling error in turbomachinery aeroelastic calculations on three test cases: the 10th and 11th Standard Configurations, a compressor and a turbine cascade that are widely used to validate aeroelastic methods~\citep{BolcsFransson1986,FranssonVerdon1993,Fransson1999}, and the NASA Rotor~67 transonic fan.  The compressor cascade tests the model near flutter and at resonance, the turbine cascade allows the force phase and the time step to be varied systematically, and Rotor~67 demonstrates that the error model also holds for a three-dimensional blade.  After the cases are validated (Section~\ref{sec:verification}), the measured damping errors are compared with the predictions of Section~\ref{sec:pairing} (Section~\ref{sec:collapse}), and their effect on predicted flutter and forced response is examined (Section~\ref{sec:reversal}). %

\subsection{Test cases and validation}
\label{sec:verification}

\subsubsection{10th Standard Configuration}
\label{sec:tenth}

\begin{figure}[htbp]
  \centering
  \includegraphics[width=\linewidth]{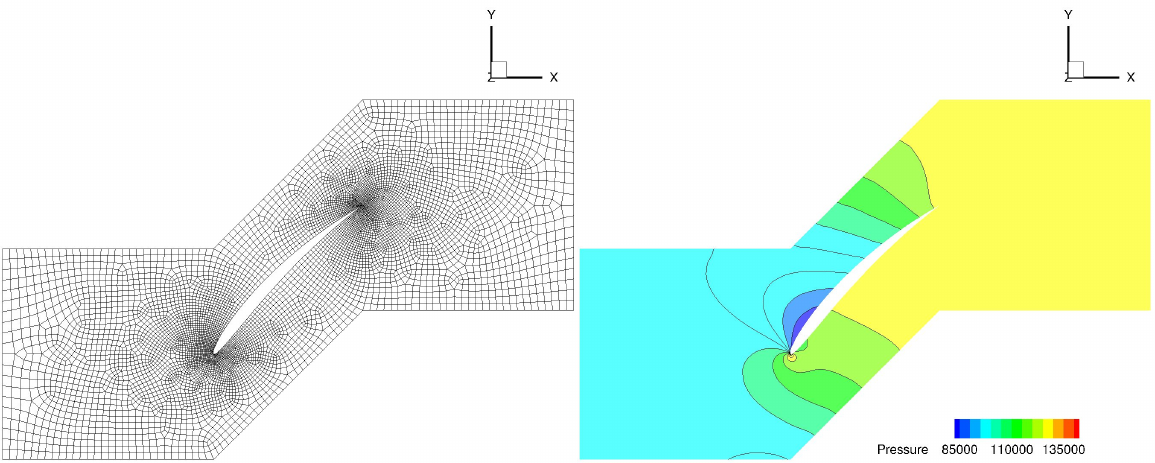}\\[-2pt]
  {\small\makebox[0.5\linewidth]{(a)}\makebox[0.5\linewidth]{(b)}}\\[4pt]
  \includegraphics[width=.55\linewidth]{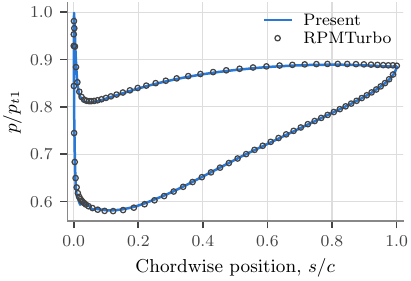}\\
  {\small (c)}
  \caption{Steady flow in the 10th Standard Configuration at inlet Mach number 0.7.  (a) Single-passage mesh.  (b) Static pressure (Pa).  (c) Blade-surface static pressure normalized by the inlet total pressure: present solution and RPMTurbo reference~\citep{RPMTurboSC10}.}
  \label{fig:tenth_mesh_and_pressure}
\end{figure}

The compressor profile combines a modified NACA 0006 thickness distribution with a circular-arc camber line whose maximum camber is \SI{5}{\percent} of the chord~\citep{FranssonVerdon1993,RPMTurboSC10}.  The stagger angle is $45^\circ$ and the pitch-to-chord ratio is one.  The inlet total pressure and temperature are \SI{140.548}{kPa} and \SI{316.22}{K}, the inlet flow angle is $55^\circ$, and the exit static pressure of \SI{122.5}{kPa} gives an inlet Mach number of 0.7.  The flow is modelled as inviscid.  Unstructured quadrilateral meshes are generated on the blade-to-blade section and then extruded in the spanwise direction by 0.1 chord.  The coarse, medium and fine meshes have \num{22320}, \num{36711} and \num{79149} hexahedral cells.  The blade-surface pressure computed on the medium mesh agrees closely with the reference (Fig.~\ref{fig:tenth_mesh_and_pressure}).

\begin{figure}[htbp]
  \centering
  \includegraphics{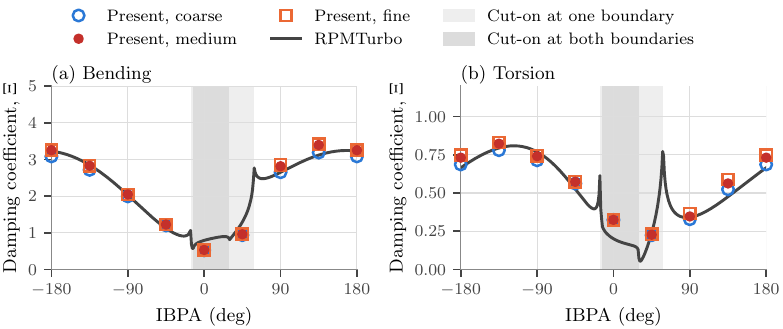}
  \caption{Aerodynamic damping coefficient of the 10th Standard Configuration in (a) bending and (b) torsion on three meshes, with RPMTurbo~\citep{RPMTurboSC10}.  Shading: cut-on IBPAs (Eq.~\eqref{eq:compressor-cut-on}).}
  \label{fig:tenth_damping}
\end{figure}

The blades undergo prescribed bending normal to the chord with amplitude $h=0.01c$ ($0.005c$ at six IBPAs on the fine mesh) or torsion about mid-chord with amplitude $\alpha=\SI{0.01}{rad}$, at reduced frequency $k=\omega c/U_1=0.5$ based on the inlet velocity $U_1$. The aero-damping coefficient $\Xi$ is computed as:
\begin{equation}
	\Xi=-\frac{W_a}{\pi h^2\left(p_{t1}-p_1\right)b},
	\label{eq:damping-coefficient}
\end{equation}
where $W_a$ is the aerodynamic work on one blade over a cycle, $h$ is the bending amplitude, $b$ the span and $p_{t1}-p_1$ the inlet total-to-static pressure difference.  For torsion, $\alpha c$ replaces $h$.  Positive $\Xi$ means that the fluid removes energy from the blade.  Figure~\ref{fig:tenth_damping} compares $\Xi$ on the coarse, medium and fine meshes with the RPMTurbo reference.  The medium and fine meshes agree to within about \SI{5}{\percent} in both modes, so the medium mesh is used in the coupled calculations.  The coarse mesh lies closest to RPMTurbo, whose mesh has a similar resolution.  %

The larger differences, at $0^\circ$ in both modes and at $+45^\circ$ in bending, occur where acoustic waves are cut on.  A pressure wave $\exp[\mathrm{i}(\omega t-\kappa y)]$ has the tangential wavenumber $\kappa=-\sigma/\tau$, set by the IBPA and the pitch $\tau$.  In a uniform flow with axial and tangential velocities $U$ and $V$ and sound speed $a$, the wave propagates without decay when
\begin{equation}
  (\omega-V\kappa)^2>(a^2-U^2)\kappa^2.
  \label{eq:compressor-cut-on}
\end{equation}
The mean flow one chord from the blade gives the cut-on ranges $-13^\circ<\sigma<59^\circ$ at the inlet and $-16^\circ<\sigma<30^\circ$ at the exit.  These ranges are shaded in Fig.~\ref{fig:tenth_damping}, and their inlet limits coincide with the acoustic resonances of the reference.  Within these ranges the absolute damping depends on where the boundaries are placed (Section~\ref{sec:reflection}).

The damping coefficient depends only on the force component in phase with the blade velocity, so this comparison does not test the force phase.  The force phase, however, sets the staggered error (Eq.~\eqref{eq:damping-error}) and determines which mode is used for the coupled tests.  On the medium mesh, the force phase of these calculations (Eq.~\eqref{eq:force-phase}, values in Supplementary Section~S1) shows that the generalized force lags the displacement by $85^\circ$ to $99^\circ$ in bending, close to the quadrature at which the leading staggered error vanishes, and by $19^\circ$ to $50^\circ$ in torsion.  The coupled tests therefore use the torsion mode.

\FloatBarrier
\subsubsection{11th Standard Configuration at transonic condition}
\label{sec:eleven}

\begin{figure}[htbp]
  \centering
  \includegraphics[width=\linewidth]{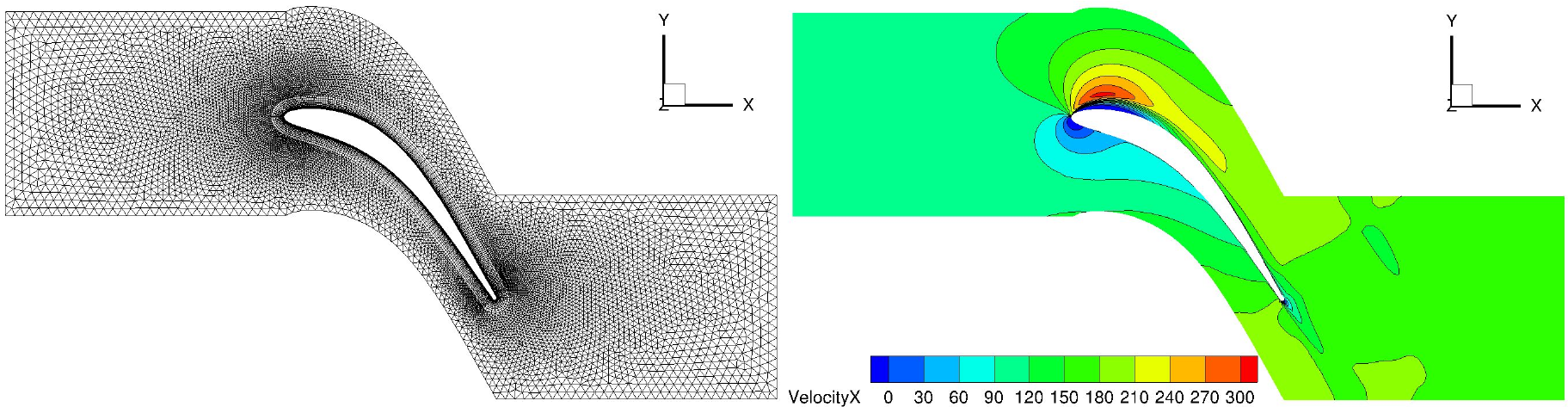}\\[-2pt]
  {\small\makebox[0.5\linewidth]{(a)}\makebox[0.5\linewidth]{(b)}}\\[4pt]
  \includegraphics[width=.55\linewidth]{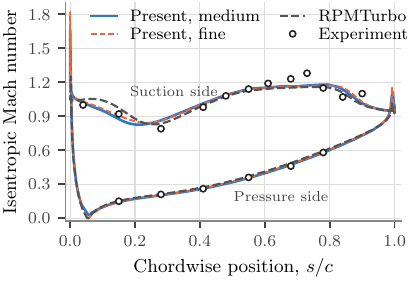}\\
  {\small (c)}
  \caption{Steady flow in the 11th Standard Configuration at the transonic off-design condition.  (a) Mesh.  (b) Axial velocity (m/s).  (c) Midspan isentropic Mach number on the medium and fine meshes, with RPMTurbo~\citep{RPMTurboSC11} and measurements on blades 8 and 9 (circles)~\citep{Fransson1999,RPMTurboSC11}.}
  \label{fig:eleventh-steady}
\end{figure}

The mid-span section of the turbine is modelled as a linear cascade at its transonic off-design condition~\citep{Fransson1999,RPMTurboSC11}.  The chord and pitch are \SI{77.8}{mm} and \SI{56.55}{mm}, and the stagger angle is $-40.85^\circ$.  The inlet total pressure is \SI{229.8}{kPa}, the inlet flow angle is $34^\circ$, and the exit isentropic Mach number is 0.99.  The inlet total temperature of \SI{340}{K} follows the reference calculation and gives a Reynolds number of $1.18\times10^6$.  The flow is computed with the $k$--$\omega$ model.  Semi-structured meshes are generated on the blade-to-blade section and then extruded in the spanwise direction by three cell layers.  The medium mesh has \num{22432} cells and the fine mesh has \num{81344} cells.  The flow has a suction-side separation bubble near the leading edge (Fig.~\ref{fig:eleventh-steady}).  The computed surface isentropic Mach number follows the measured trend on both surfaces but underpredicts the suction-side measurement at $s/c=0.73$.

Rigid bending normal to the chord is prescribed with amplitude $h/c=3.50\times10^{-3}$ at \SI{211.8}{Hz}, close to the measured \SI{211.6}{Hz}~\citep{RPMTurboSC11}.  With the exit reference velocity $U_2=\SI{334.7}{m/s}$, the reduced frequency is $k=\omega c/U_2=0.309$.  In Eq.~\eqref{eq:damping-coefficient}, $p_{t1}-p_1=\SI{23.5}{kPa}$ and $b=\SI{0.01}{m}$.  For nonzero IBPAs, the medium-mesh passage is repeated over the smallest domain over which the travelling wave repeats: two passages at $180^\circ$, four at $\pm90^\circ$ and eight at $\pm45^\circ$ and $\pm135^\circ$. %

The local pressure response can be compared directly with measurements through the complex unsteady pressure coefficient
\begin{equation}
  \widetilde{C}_p = \frac{c}{h}\frac{\widetilde{p}}{p_{t1}-p_1},
  \label{eq:unsteady-pressure-coefficient}
\end{equation}
where $\widetilde p$ is the complex amplitude of the unsteady surface pressure.  This coefficient provides the comparison with measurements.  The computed $\widetilde C_p$ agrees well with the experimental data on the pressure surface, where the flow is attached.  On the suction surface, the flow separates near the leading edge, and the agreement is less close.  The CFD solution of Huang et al.~\citep{HuangLiuPetrieRepar2021} shows the same pattern: both solutions reproduce the peak magnitude near the suction-side leading edge, and both depart from the measured phase downstream of the separation.

\begin{figure}[htbp]
  \centering
  \includegraphics[width=\linewidth]{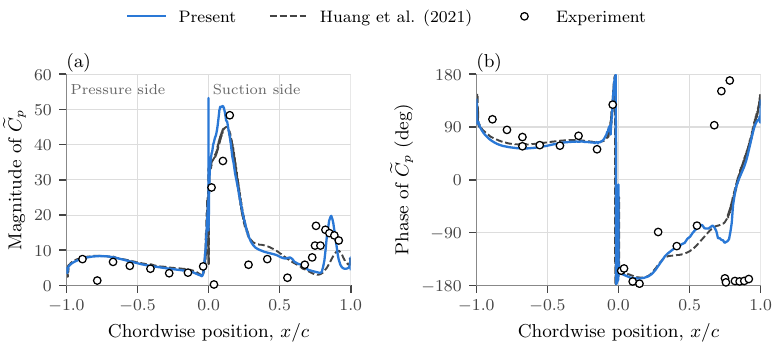}
  \caption{11th standard configuration, (a) Magnitude and (b) phase of $\widetilde{C}_p$ at $\mathrm{IBPA}=180^\circ$: present prediction, the CFD solution of Huang et al.~\citep{HuangLiuPetrieRepar2021} (digitized from their figure) and experiment~\citep{Fransson1999,RPMTurboSC11}.  Negative $x/c$ denotes the pressure side.}
  \label{fig:eleven_unst_cp}
\end{figure}

\begin{figure}[htbp]
  \centering
  \includegraphics{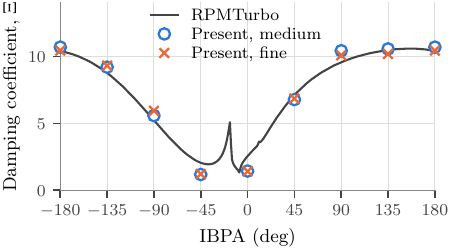}
  \caption{Aerodynamic damping coefficient $\Xi$ of the 11th Standard Configuration over the IBPA, prescribed bending: present prediction on the medium and fine meshes and RPMTurbo~\citep{RPMTurboSC11}.}
  \label{fig:aero_damping_11th}
\end{figure}

Figure~\ref{fig:aero_damping_11th} compares the computed aerodynamic damping coefficient with the RPMTurbo calculations~\citep{RPMTurboSC11}, which serve as a computational reference.  The present results agree well with the reference at six of the eight IBPAs and reproduce the variation of the damping with IBPA, including the locations of the maximum and the minimum.  Near the minimum, at $-45^\circ$ and $0^\circ$, the present damping is lower.  At $0^\circ$, the plane wave is cut on, so the damping depends on the boundary placement, and non-reflecting boundaries bring it closer to the reference (Section~\ref{sec:reflection}).  The coupling study uses the damping of the present flow solver as its reference.  These differences change the force phase, and the model evaluates the coupling error with the force phase of each calculation.  Across the eight IBPAs, the force lags the displacement by between $50^\circ$ and $141^\circ$, and by close to $90^\circ$ at $45^\circ$.  These IBPAs therefore lie on both sides of quadrature, and Section~\ref{sec:ibpa} uses them to test whether the sign of the coupling error follows the force phase.

\FloatBarrier

\subsubsection{Transonic fan rotor (NASA Rotor~67)}
\label{sec:rotor-case}

\begin{figure}[htbp]
  \centering
  \includegraphics{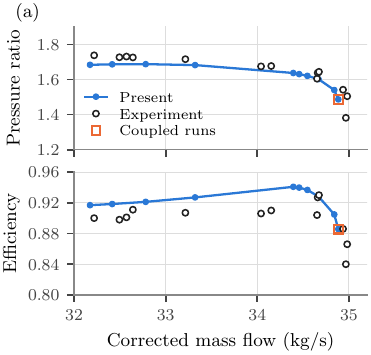}\hspace{1em}%
  \includegraphics{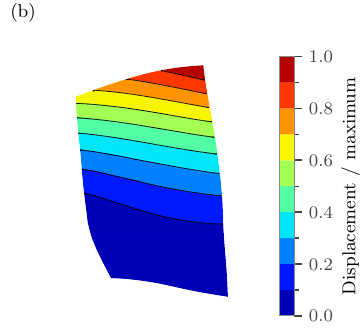}
  \caption{Rotor 67.  (a) Total pressure ratio and adiabatic efficiency at design speed: present calculation, experiment~\citep{Strazisar1989} and the operating point of the coupled calculations.  (b) First mode at \SI{533.8}{Hz}: displacement magnitude relative to its maximum.}
  \label{fig:r67-modes}
\end{figure}

NASA Rotor~67 is a 22-blade transonic fan with a tip clearance of \SI{1.0}{mm}, operated here at its design speed of \SI{16043}{rpm} near its choked mass flow~\citep{Strazisar1989}.  Figure~\ref{fig:r67-modes}(a) compares the computed design-speed characteristic with the measurements.  The characteristic is computed on a passage mesh of \num{705052} cells, which reproduces the mass flow of the coupled calculations at their operating point to within \SI{0.1}{\percent}.  The computed choking mass flow is within \SI{0.3}{\percent} of the measured value of \SI{34.96}{kg/s}, the peak efficiency is within 0.01 of the measured value, and the near-stall pressure ratio is \SI{3}{\percent} below the measurement.  The titanium-alloy blade (Young's modulus \SI{110.5}{GPa}, Poisson's ratio 0.31, density \SI{4430}{kg/m^3}) is clamped at the hub and prestressed by the centrifugal load, and its natural modes are computed with CalculiX~\citep{Dhondt2004}.  The flow is computed with the $k$--$\omega$ model and viscous hub, casing and blade walls.  The structural model retains the first three modes, at \SIlist{533.8;1237.3;1754.5}{Hz}, and only the first, shown in Fig.~\ref{fig:r67-modes}(b), is excited.  This flap mode, which has been associated with part-speed stall flutter in fans~\citep{VahdatiCumpsty2016}, has its largest displacement near the tip.  Because all blades vibrate in phase, a single passage mesh is used.  The coupled calculations use \num{583382} cells, and a finer mesh of \num{846432} cells serves as a check.  The flap force lags the displacement by about $26^\circ$, so the rotor tests a large staggered error on a three-dimensional blade.  Because the coupling error is measured within each calculation (Section~\ref{sec:measurement}), the rotor case requires a correct operating point and a realistic flap-mode force rather than unsteady measurements.  The near-choke operating point gives a well-converged steady flow, and the coupling error depends on the flow only through the force phase.

Each blade row is also computed on a finer mesh (Supplementary Table~S2).  The aerodynamic damping changes by about \SI{1}{\percent} in the turbine and the rotor and by up to \SI{5}{\percent} in the compressor.  Near flutter, where the damping approaches zero, the neutral frequency of the compressor torsion mode moves by only \SI{0.2}{\percent}.  On both meshes, the staggered error and, near flutter, the normalized damping shift follow the model.

\subsection{Comparison of the harmonic model with coupled calculations}
\label{sec:collapse}

This section compares the harmonic model of Section~\ref{sec:pairing} with coupled calculations of all three blade rows.  All calculations are free decays without structural damping (Section~\ref{sec:measurement}).  The model is first evaluated with the force phase measured in each coupled run, to test whether it explains the measured error, and then with the force phase of a prescribed-motion calculation, to test whether it predicts the error before coupling.  Because both damping measures come from the same run, the comparison needs no strongly coupled reference calculation.  All coupled calculations and their convergence checks are listed in Supplementary Section~S1.  The number of pseudo-time iterations is matched to the purpose of each run: 40 iterations of ten Jacobi sweeps per step where the runs compare the coupling schemes, whose error depends on the flow only through the measured force phase, 160 for the time-step studies and the turbine flutter calculations, and up to 640 near the compressor flutter boundary.  Doubling the iterations from 160 to 320 changes the aerodynamic damping by at most \SI{0.03}{\percent} on the production compressor and turbine meshes.

Each free decay is started from the steady flow, whose generalized force is subtracted from the aerodynamic load.  Both damping measures and the force phase $\varphi$ of Eq.~\eqref{eq:force-phase} are evaluated from the fourth vibration cycle to the end of the run.  The phase is obtained from least-squares harmonic fits of the modal displacement and the generalized force (Supplementary Section~S1).  Where the aerodynamic stiffness shifts the vibration frequency appreciably, this frequency is obtained from the zero crossings of the displacement and is used in the fit, in the phase advance per step and in the cycle count of Eq.~\eqref{eq:measured-damping}.

\subsubsection{Effect of time step on the damping error}
\label{sec:decay}

\begin{figure}[htbp]
  \centering
  \includegraphics{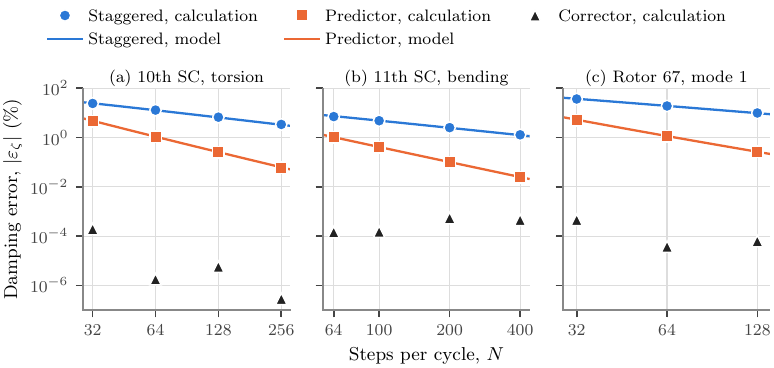}
  \caption{Damping error against steps per cycle at $\mathrm{IBPA}=0^\circ$: (a) 10th Standard Configuration, torsion, (b) 11th Standard Configuration, bending, (c) Rotor~67, first mode.  Lines: Eq.~\eqref{eq:damping-error} at the mean force phase of the coupled runs.  The corrector model error is zero.}
  \label{fig:coupling-timestep}
\end{figure}

Figure~\ref{fig:coupling-timestep} shows the damping error of the three coupling schemes against the number of steps per cycle for one mode of each blade row at $\mathrm{IBPA}=0^\circ$: compressor torsion at $k=0.5$, turbine bending and the first flap mode of Rotor~67.  Because the IBPA enters the model only through the force phase, the time-step dependence is examined at a single IBPA, and Section~\ref{sec:ibpa} examines the effect of the force phase over all IBPAs.  In these modes, the force lags the displacement by $26^\circ$ to $52^\circ$, so the staggered error is large enough to show its convergence.  Compressor bending and turbine torsion are examined elsewhere, because their forces lie near quadrature, where the leading staggered error vanishes, and near antiphase, where the relative error is undefined (Section~\ref{sec:flutter}).

Figure~\ref{fig:coupling-timestep} leads to three conclusions.  First, the errors converge at the orders predicted by Eq.~\eqref{eq:error-leading}.  The staggered error halves with each halving of the time step, the predictor error falls by a factor of four, and the corrector error is negligible, below \SI{6e-4}{\percent} (\ref{app:corrector-gap}), at the resolution of the damping measurement.  Second, Eq.~\eqref{eq:damping-error}, evaluated at the measured force phase, reproduces the staggered and predictor errors in all three blade rows to within \SI{0.4}{\percent} of the aerodynamic damping (Supplementary Section~S2).  The damping from the fluid work differs between schemes by less than \SI{0.4}{\percent}, so the three schemes compute the same flow, and the difference in $\zeta_s$ is the coupling error.  Third, the staggered error grows as the force approaches the displacement phase, because such a force produces little damping but a large damping shift.  The rotor, whose force lags by only $26^\circ$, therefore shows the largest error.  At 64 steps per cycle, staggered coupling overestimates the damping in all three blade rows, by \SIrange{7}{19}{\percent}, so the uncorrected scheme is unconservative for these modes.

The coupling error also exceeds the time-step error of the flow solution.  At 64 steps per cycle, the compressor flow is converged to within \SI{0.1}{\percent}, whereas the staggered damping is \SI{13}{\percent} too high, and in the turbine the staggered error is 1.6 to 1.8 times the flow error at every time step tested (Supplementary Table~S4).

\subsubsection{Effect of force phase on the sign of the damping error}
\label{sec:ibpa}

\begin{figure}[tbp]
  \centering
  \includegraphics{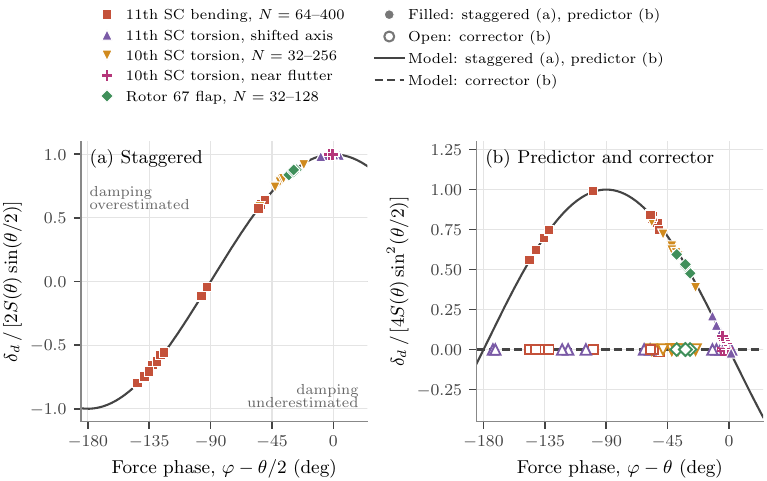}
  \caption{Normalized damping shift of the 124 free decays of Section~\ref{sec:ibpa}, divided by its time-step factor (Eq.~\eqref{eq:shift-collapse}): (a) staggered, (b) predictor and corrector, normalized as the predictor.  Lines: model.  Positive values indicate overestimated damping.  $N=64$ unless stated otherwise.}
  \label{fig:coupling-ibpa}
\end{figure}

The force phase of Eq.~\eqref{eq:force-phase} varies with the IBPA and the mode.  Figure~\ref{fig:coupling-ibpa} shows how the coupling error follows this phase for 124 free decays with the original inlet and exit boundaries.  These cover bending, torsion and flap modes of the three blade rows, including turbine torsion about shifted axes and compressor torsion near flutter (Section~\ref{sec:torsion-flutter}), with 32 to 400 steps per cycle and force phases from $-168^\circ$ to $+7^\circ$.  Because the relative error is undefined where the aerodynamic damping passes through zero, the figure shows the normalized damping shift instead.  Dividing Eq.~\eqref{eq:shift-exact} by its time-step factor gives
\begin{equation}
  \frac{\delta_d}{2S(\theta)\sin(\theta/2)}=\cos\!\left(\varphi-\frac{\theta}{2}\right),
  \qquad
  \frac{\delta_d}{4S(\theta)\sin^2(\theta/2)}=-\sin(\varphi-\theta),
  \label{eq:shift-collapse}
\end{equation}
so the model reduces to a single curve for each scheme, independent of the time step, and to zero for the corrector.  The staggered shift depends only on $\varphi-\theta/2$ and the predictor shift only on $\varphi-\theta$, which therefore form the horizontal axes of Fig.~\ref{fig:coupling-ibpa}(a) and~(b).

All runs collapse onto these curves, to within 0.023 for the staggered scheme and 0.05 for the predictor.  Staggered coupling overestimates the damping when the force component in phase with the displacement is positive, $|\varphi-\theta/2|<90^\circ$, and underestimates it otherwise (Fig.~\ref{fig:coupling-ibpa}(a)).  The sign of the error therefore depends on the mode and the IBPA.  For compressor torsion, the force lags the displacement by only $19^\circ$ to $51^\circ$, so staggered coupling overestimates the damping at all four IBPAs, by up to \SI{28}{\percent} at 64 steps per cycle.  For turbine bending, the lag spans $50^\circ$ to $141^\circ$ over the eight IBPAs, so the error changes sign.  Adjacent IBPAs can then have errors of opposite sign: near the minimum of the damping curve, staggered coupling overestimates the damping at $0^\circ$ and underestimates it at $-45^\circ$.  The predictor overestimates the damping for $-180^\circ+\theta<\varphi<\theta$, a range that includes every damped mode except those within one time step of antiphase (Fig.~\ref{fig:coupling-ibpa}(b)).  The corrector shows no shift.  For the damped modes of Supplementary Tables~S5, S7 and~S8, the measured relative errors of the staggered and predictor schemes agree with Eq.~\eqref{eq:damping-error} to within \SI{0.4}{\percent} of the aerodynamic damping.  Near flutter, the signed shift is compared instead (Section~\ref{sec:torsion-flutter}).  This agreement also verifies the implementation of the three coupling schemes, because an error in the load transfer, the structural update or the evaluation of the work would move the runs off the curves.

\subsubsection{Damping error predicted from prescribed-motion calculations}
\label{sec:prediction}

\begin{figure}[htbp]
  \centering
  \includegraphics{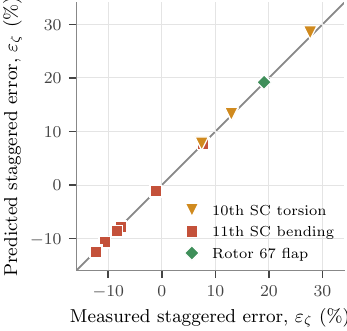}
  \caption{Staggered damping error at $N=64$: predicted before coupling from the force phase of prescribed-motion calculations, against the measured error.  The diagonal marks exact agreement.  Values are listed in Supplementary Table~S6.}
  \label{fig:apriori}
\end{figure}

In Sections~\ref{sec:decay} and~\ref{sec:ibpa}, Eq.~\eqref{eq:damping-error} is evaluated with the force phase measured in each coupled run.  This phase is set by the aerodynamic response to the blade motion, so a prescribed-motion calculation provides it before any coupled run, and the coupling error can be predicted in advance.  Figure~\ref{fig:apriori} compares this prediction with the measured staggered error.  In all three blade rows, the predicted error agrees with the measured error to within \SI{0.8}{\percent} of the aerodynamic damping, or \SI{4}{\percent} of the measured error (Supplementary Table~S6).  The agreement is closest for the turbine and the rotor, whose prescribed-motion calculations use the mesh, starting solution, time step and inner iterations of the coupled runs and reproduce the coupled force phase to within $0.1^\circ$ (Supplementary Tables~S5 and~S6).  The compressor prediction uses the IBPA sweep of Section~\ref{sec:tenth}, computed with 200 steps per cycle and different inner iterations, and still agrees to within \SI{0.8}{\percent}.  A routine prescribed-motion calculation therefore predicts the coupling error, and matching the settings of the planned coupled run improves the prediction further.  Section~\ref{sec:summary} uses this prediction to choose the time step.

\subsubsection{Effect of boundary reflections at a cut-on IBPA}
\label{sec:reflection}

\begin{figure}[htbp]
	\centering
	\includegraphics{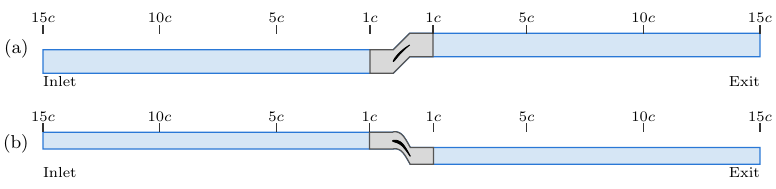}
	\caption{Computational domains of (a) the 10th and (b) the 11th Standard Configuration with the inlet and exit 15 chords from the blade: original passage (grey) and extension (blue).  Ticks: boundary locations tested.}
	\label{fig:domains}
\end{figure}

When the IBPA lies in a cut-on range of Eq.~\eqref{eq:compressor-cut-on}, the pressure waves generated by the vibrating blades reach the inlet and exit without decaying, and any reflected wave returns to the blade and changes the computed damping.  This section tests how sensitive the damping is to this effect and whether the coupling-error model remains valid.  At $\mathrm{IBPA}=0^\circ$, where a plane acoustic wave is cut on in both cascades, the inlet and exit are placed 1, 5, 10 and 15 chords from the blade (Fig.~\ref{fig:domains}).  On the 15-chord domains, the original boundary conditions are also replaced with the non-reflecting condition of Giles~\citep{Giles1990}, which reduces the returning wave at the exit from more than \SI{96}{\percent} of the outgoing amplitude to below \SI{0.1}{\percent} (Supplementary Section~S4).

\begin{figure}[htbp]
  \centering
  \includegraphics{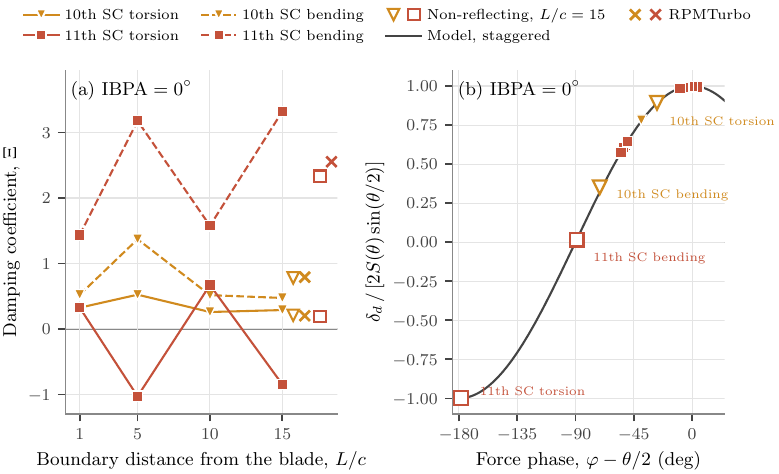}
  \caption{Effect of the inlet and exit boundaries at $\mathrm{IBPA}=0^\circ$: original boundaries (filled) and non-reflecting boundaries at 15 chords (open).  (a) Prescribed-motion damping coefficient, with RPMTurbo (crosses)~\citep{RPMTurboSC10,RPMTurboSC11}.  (b) Normalized staggered shift, as in Fig.~\ref{fig:coupling-ibpa}(a).  Line: model.}
  \label{fig:reflection}
\end{figure}

With the original boundary conditions, the damping changes from one boundary location to the next without converging (Fig.~\ref{fig:reflection}(a) and Supplementary Tables~S9 and~S10), and in turbine torsion it even changes sign, so the predicted stability depends on the domain length.  With the non-reflecting boundaries, the damping agrees well with the RPMTurbo values~\citep{RPMTurboSC10,RPMTurboSC11}, which are also computed with a non-reflecting treatment.%

The coupling-error model remains valid with either boundary treatment, because it uses the amplitude and phase of the generalized force, which already contain any reflection.  In turbine torsion, changing the boundary treatment changed the staggered shift by a factor of 2.3, from $-3.8$ to $-8.8\times10^{-6}$, and the model reproduced both values (Supplementary Section~S4).  The normalized staggered shift of all 19 free decays at $\mathrm{IBPA}=0^\circ$, 15 with the original boundaries and four with the non-reflecting boundaries on the 15-chord meshes of Fig.~\ref{fig:domains}, therefore follows Eq.~\eqref{eq:shift-exact} to within 0.03 (Fig.~\ref{fig:reflection}(b)), and the predictor shifts agree equally well (Supplementary Table~S12).  The model holds even for turbine torsion, where the non-reflecting boundaries reverse the sign of the damping.  Changing the boundary treatment therefore changes both the aerodynamic damping and the damping shift, and the model predicts the shift from the force amplitude and phase of each calculation.

\subsection{Effect of the damping error on flutter and forced response}
\label{sec:reversal}

The damping shift of Eq.~\eqref{eq:shift-exact} has three consequences for blade-row predictions: staggered coupling can hide flutter, report flutter where there is none, and change the resonant amplitude.  Section~\ref{sec:torsion-flutter} demonstrates the first two and Section~\ref{sec:forced} the third.

\subsubsection{Shift of the flutter boundary}
\label{sec:torsion-flutter}

Near a flutter boundary, the generalized force is nearly in phase or in antiphase with the displacement, so the fluid adds or removes almost no energy per cycle (Eq.~\eqref{eq:harmonic-work}).  The phase lag $\theta$ of staggered coupling can then reverse the sign of the work, and hence of the damping (Eq.~\eqref{eq:masked-window}).  If the force leads the displacement by less than $\theta$, the delayed load removes energy that the fluid supplies, and a fluttering mode is predicted to decay.  This masked flutter is unconservative.  If the force lags the displacement by slightly less than $180^\circ$, within $\theta$ of antiphase, the delayed load supplies energy that the fluid removes, and a stable mode is predicted to flutter.  This spurious flutter, a numerical instability caused by the negative artificial damping of the coupling delay~\citep{PipernoFarhat2001}, is conservative.

\paragraph{Masked flutter}

In the compressor, the torsion mode at $\mathrm{IBPA}=90^\circ$ is brought to its flutter boundary by lowering its structural frequency at fixed modal mass.  The pressure waves are cut off at this IBPA, so the inlet and exit boundaries have little effect on the result.  The modal corrector, which has no load delay, places the flutter boundary at $k=0.1668$.  Here $k$ is based on the vibration frequency, which lies below the structural frequency because of aerodynamic stiffness.  The modal energy $\tfrac12K_i|\hat q|^2$ in the damping and in the normalized shift is therefore replaced by its mean over the cycle, $\tfrac14K_i|\hat q|^2(1+r^2)$, with $r=\omega/\omega_i$ (Supplementary Section~S3).

\begin{figure}[htbp]
  \centering
  \includegraphics{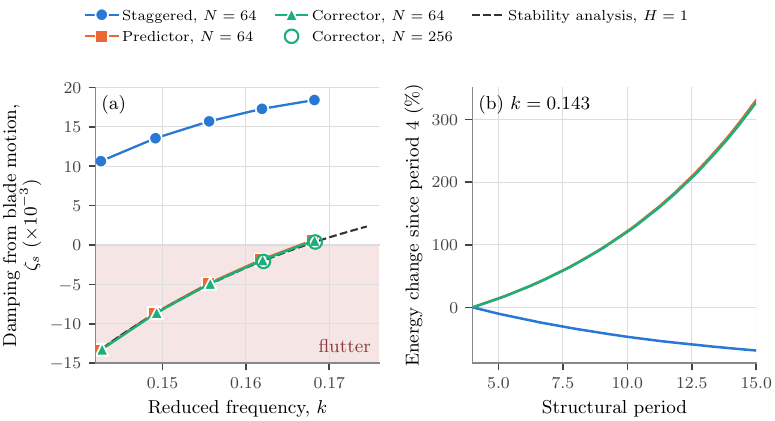}
  \caption{Masked flutter of the compressor torsion mode at $\mathrm{IBPA}=90^\circ$.  (a) Damping from the blade motion, with the stability analysis of Eq.~\eqref{eq:pk} for $H=1$.  Shading indicates flutter.  (b) Modal-energy change at $k=0.143$.}
  \label{fig:torsion-flutter}
\end{figure}

A frequency-domain stability analysis provides an independent prediction of the flutter boundary, without a coupled calculation.  Seven prescribed-motion calculations give the aerodynamic influence coefficient $\mathcal A(k)=\hat Q/\hat q$ over the frequency range.  The complex eigenvalue $\lambda$ of the blade motion then satisfies the homogeneous form of Eq.~\eqref{eq:forced-prediction},
\begin{equation}
  m_i \lambda^2+K_i-H\mathcal{A}(k)=0,
  \label{eq:pk}
\end{equation}
where $m_i$ and $K_i$ are the modal mass and stiffness of the coupled runs and $H$ is the transfer function of the coupling scheme (Eq.~\eqref{eq:coupling-filter}).  As in the p--k method~\citep{Hassig1971}, Eq.~\eqref{eq:pk} is solved iteratively until the frequency at which $\mathcal A$ is evaluated matches $\mathrm{Im}\,\lambda$, and the damping ratio $-\mathrm{Re}\,\lambda/|\lambda|$ is positive for a decaying motion and negative for flutter.  With $H=1$, the transfer function of the corrector, this analysis places the flutter boundary at $k=0.1672$, in agreement with the corrector calculations (Fig.~\ref{fig:torsion-flutter}(a)).

Below the flutter boundary, staggered coupling masks flutter.  At all four frequencies below the boundary, the corrector motion grows, whereas the staggered motion decays (Fig.~\ref{fig:torsion-flutter}).  The two calculations use the same flow solver, mesh, mode and time step, and the masking persists on the fine mesh (Supplementary Table~S2).  The force phase explains this reversal.  In the corrector runs, the force leads the displacement by $0.5^\circ$ at $k=0.162$ and by $2.6^\circ$ at $k=0.143$ (Supplementary Table~S3), so the fluid supplies energy and the motion grows.  Because the blade vibrates below its structural frequency, on which $N=64$ is based, one time step spans $\theta=4.7^\circ$ and $4.5^\circ$ of the cycle at these frequencies.  The delay therefore turns the small lead into a lag, and the delayed load removes energy that the fluid supplies.

This masking is predicted without a coupled calculation.  With the staggered $H$ in Eq.~\eqref{eq:pk}, the stability analysis predicts decay at all four frequencies, in agreement with the staggered calculations.  Evaluated with the frequency, force amplitude and phase from this analysis, Eq.~\eqref{eq:shift-exact} reproduces the measured damping shifts at these four frequencies and at $k=0.168$ to within \SI{0.5}{\percent} (Supplementary Section~S3).  Near flutter, the comparison uses the signed shift $\zeta_s-\zeta_a$ rather than the relative error.  In a growing or decaying motion, the force component in phase with the displacement also does work.  This work changes $\zeta_a$ and makes the relative error unreliable, whereas the signed shift remains accurately predicted.  Above the boundary, at $k=0.168$, all three schemes predict decay, but the staggered scheme gives 32 times the damping of the corrector.  The model thus predicts the bias on both sides of the flutter boundary, including cases where the stability verdict is correct but the damping is greatly exaggerated.

\begin{figure}[tbp]
  \centering
  \includegraphics{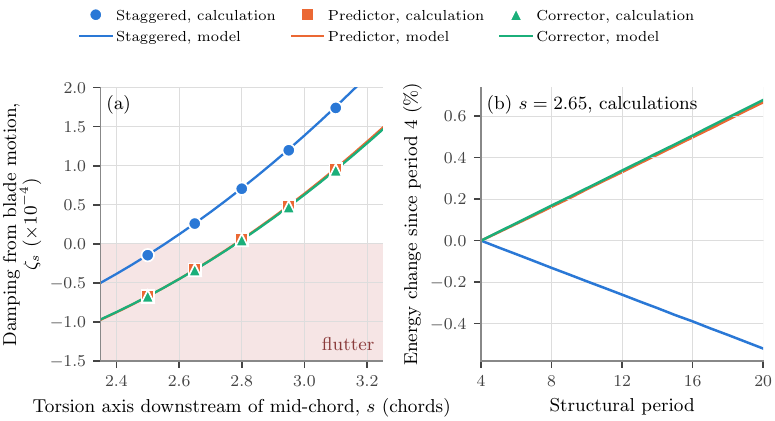}
  \caption{Masked flutter of the 11th Standard Configuration in torsion about an axis $s$ chords downstream of mid-chord, $\mathrm{IBPA}=0^\circ$, $N=64$.  (a) Damping from the blade motion, with the stability analysis of each scheme (lines).  Shading indicates flutter.  (b) Modal-energy change at $s=2.65$.}
  \label{fig:coupling-flutter}
\end{figure}

Staggered coupling also masks flutter in the turbine cascade.  The bending mode at $\mathrm{IBPA}=0^\circ$ remains stable at every frequency tested (Supplementary Section~S3), so the test uses torsion about an axis on the extended chord line, $s$ chords downstream of mid-chord.  Rotation about such an axis combines torsion about mid-chord with bending normal to the chord, of amplitude $s\,c$ per radian of twist~\citep{PanovskyKielb2000,Vega2016}, so the axes tested, $s=2.50$ to $3.10$, represent a bending-dominated mode with moderate twist.  The torsion-axis location is the mode-shape parameter commonly used to assess the flutter of low-pressure turbine blades~\citep{NowinskiPanovsky2000,PanovskyKielb2000}, whose first bending and torsion modes are the most unstable~\citep{Vega2016}.  Moving the axis changes the force phase continuously, so a sweep of $s$ locates the flutter boundary.  The predictor and corrector calculations place this boundary at $s=2.78$, and staggered coupling moves it upstream to $s=2.56$, the axis at which the force leads the motion by one time step (Fig.~\ref{fig:coupling-flutter}).  Between these axes, the staggered motion decays, whereas the predictor and corrector motions grow.  The stability analysis reproduces both boundaries with an aerodynamic influence matrix fitted to the corrector runs (lines in Fig.~\ref{fig:coupling-flutter}(a)), so the turbine masking is predicted without a staggered calculation.  The staggered shift of every run follows Eq.~\eqref{eq:shift-exact} to within \SI{0.6}{\percent} (Supplementary Section~S3).

\begin{figure}[tbp]
  \centering
  \includegraphics{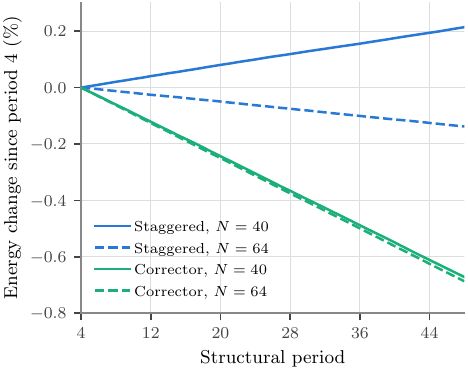}
  \caption{Spurious flutter of the 11th Standard Configuration in torsion about mid-chord, $\mathrm{IBPA}=0^\circ$, with non-reflecting boundaries: modal-energy change.  The staggered response decays at $N=64$ but grows at $N=40$.}
  \label{fig:spurious}
\end{figure}

\paragraph{Spurious flutter}
\label{sec:flutter}

Torsion about mid-chord in the turbine at $\mathrm{IBPA}=0^\circ$, computed on the 15-chord mesh with the non-reflecting boundaries of Section~\ref{sec:reflection}, shows the opposite error.  The fluid damps this mode only weakly, and the force lags the displacement by $172.8^\circ$, which is $7.2^\circ$ short of antiphase.  The staggered delay adds $\theta$ to this lag, so once $\theta$ exceeds $7.2^\circ$, that is, for fewer than about 50 steps per period, the applied load passes antiphase and the staggered calculation grows.  The prescribed-motion force phase therefore predicts this threshold before coupling.  The threshold depends on the mesh and lies near 38 steps on the 15-chord extension of the fine turbine mesh (Supplementary Section~S4).  The phase criterion nevertheless transfers between meshes, provided that the force phase is taken on the mesh of the coupled calculation.

The coupled calculations at 40 and 64 steps bracket this threshold (Fig.~\ref{fig:spurious}).  At $N=64$, the coupled force lags the displacement by $173.0^\circ$, and the delay $\theta=5.6^\circ$ brings the applied load to $178.6^\circ$, short of antiphase, so the staggered response decays.  At $N=40$, the lag of $173.3^\circ$ and $\theta=9.0^\circ$ give $182.3^\circ$, past antiphase, and the staggered response grows, whereas the corrector response decays at the fluid damping.  The measured shifts agree with Eq.~\eqref{eq:shift-exact} to within \SI{0.2}{\percent} (Supplementary Section~S4).  Staggered coupling thus gives a false, though conservative, flutter warning at the larger time step.

\subsubsection{Resonant amplitude in forced response}
\label{sec:forced}

Staggered coupling also changes the resonant amplitude.  To isolate this effect, a stable mode of each cascade is driven by a harmonic generalized force $F\cos\omega t$, applied directly to the modal equation, Eq.~\eqref{eq:modal-eom}, at seven frequencies around resonance.  The modes are compressor torsion at $\mathrm{IBPA}=0^\circ$ and turbine bending at $\mathrm{IBPA}=180^\circ$.  The excitation is identical for the three schemes and represents an aerodynamic excitation such as a wake.  A one-step delay of a single-harmonic excitation would change only its phase, not the steady response amplitude.  The amplitude error therefore arises solely from the transfer of the motion-dependent aerodynamic load, and applying $F$ directly to the modal equation isolates this error.

\begin{figure}[tbp]
  \centering
  \includegraphics{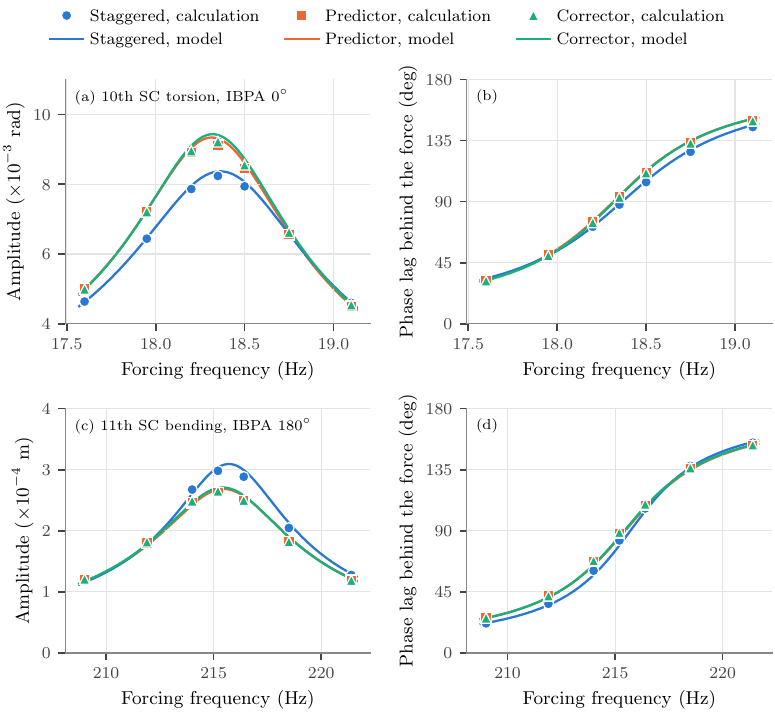}
  \caption{Forced response at $N=64$ of (a, b) compressor torsion, $\mathrm{IBPA}=0^\circ$, and (c, d) turbine bending, $\mathrm{IBPA}=180^\circ$.  Lines: Eq.~\eqref{eq:forced-prediction} with the influence coefficient of a prescribed-motion calculation.}
  \label{fig:coupling-forced}
\end{figure}

Figure~\ref{fig:coupling-forced} shows that the three schemes differ most at resonance.  Away from resonance, stiffness and inertia govern the response, and the differences between the schemes decrease.  At resonance, damping governs the response, so the damping error of staggered coupling changes the peak amplitude directly, as Eq.~\eqref{eq:resonant-amplitude-ratio} predicts.  The direction of this change follows the sign of $\cos(\varphi-\theta/2)$ in Eq.~\eqref{eq:shift-exact}.  When the force lags the displacement by less than $90^\circ-\theta/2$, as in the compressor, staggered coupling overestimates the damping and lowers the peak by about \SI{11}{\percent}, an unconservative error.  At larger lags, as in the turbine, staggered coupling underestimates the damping and raises the peak by about \SI{13}{\percent}, a conservative error.  The phase curves reflect the same damping error.  With its overestimated damping, the staggered compressor response changes phase more gradually through resonance than the corrector response, whereas the staggered turbine response, with its underestimated damping, changes phase more abruptly.  In each cascade, the predictor peak lies within about \SI{1}{\percent} of the corrector peak, so the second-order load predictor removes most of the amplitude error.

The complete forced response can be predicted before coupling.  The model lines in Fig.~\ref{fig:coupling-forced} follow from Eq.~\eqref{eq:forced-prediction}, with $\mathcal A$ taken from a single prescribed-motion calculation.  At every forcing frequency, these lines reproduce the change in amplitude to within \SI{0.5}{\percent} of the corrector amplitude in the compressor and \SI{1.5}{\percent} in the turbine.  The absolute amplitude agrees to within \SI{4}{\percent}, a difference common to the three schemes (Supplementary Section~S3).  Because $\mathcal A$ comes from the same flow solver, this agreement verifies how each scheme transfers the motion-dependent load.  The resonance shifts follow Eq.~\eqref{eq:resonant-effective-stiffness}.  The force component in phase with the displacement softens the compressor mode and stiffens the turbine mode, which moves the resonance below and above the structural frequency, respectively.  In both cascades, the delayed load raises the effective stiffness, so the model places the staggered resonance at a slightly higher frequency, a shift smaller than the spacing of the forcing frequencies.  These comparisons use the original boundaries.  At $\mathrm{IBPA}=0^\circ$, reflections from these boundaries change the aerodynamic influence coefficient of the compressor mode (Section~\ref{sec:reflection}), but the prediction includes this effect because $\mathcal A$ is computed with the same boundaries.
\FloatBarrier
\section{Discussion}
\label{sec:discussion}

\subsection{Implications for coupled blade-row calculations}
\label{sec:summary}

In coupled calculations, the aerodynamic damping is usually obtained from the decay or growth rate of the blade vibration, that is, as $\zeta_s$ (Section~\ref{sec:measurement}).  Staggered coupling changes this value by up to \SI{28}{\percent} at 64 steps per cycle away from flutter boundaries, whereas the fluid-work damping $\zeta_a$ of the same calculation agrees with that of the corrector to within \SI{0.7}{\percent}.  The error therefore lies in the blade motion and in every quantity derived from it, namely growth rates, stability predictions and forced-response amplitudes.  Convergence of the flow solution and of the aerodynamic damping therefore does not ensure an accurate coupled prediction (Section~\ref{sec:decay}).

\begin{figure}[htbp]
  \centering
  \includegraphics{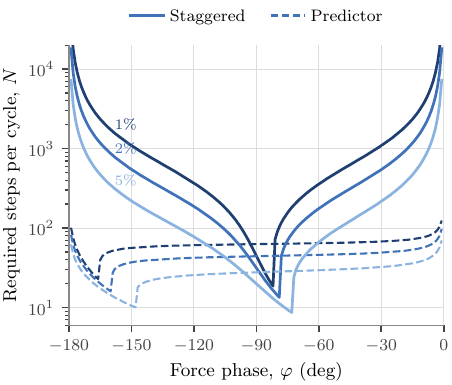}
  \caption{Smallest number of steps per cycle for which $|\varepsilon_\zeta|$ of Eq.~\eqref{eq:damping-error} stays below \SIlist{1;2;5}{\percent} (darker: tighter tolerance), for staggered (solid) and predictor (dashed) coupling.  The dips, where the error changes sign at a finite step, should not be used to select the time step.  The time step must also resolve the unsteady flow.}
  \label{fig:coupling-design}
\end{figure}

Because the coupling error depends on the flow solution only through the force phase, the time step can be chosen before coupling from the force phase of a prescribed-motion calculation (Section~\ref{sec:prediction}).  To leading order, Eq.~\eqref{eq:error-leading} gives the number of steps per cycle required for an error below a tolerance $\varepsilon_{\mathrm{tol}}$,
\begin{equation}
  N_{\mathrm{stag}}\gtrsim\frac{2\pi\,|\cot\varphi|}{\varepsilon_{\mathrm{tol}}},
  \qquad
  N_{\mathrm{pred}}\gtrsim\frac{2\pi}{\sqrt{\varepsilon_{\mathrm{tol}}}}.
  \label{eq:steps-required}
\end{equation}
Figure~\ref{fig:coupling-design} shows the exact requirements obtained from Eq.~\eqref{eq:damping-error}.  The staggered requirement is smallest at $\varphi\approx-90^\circ$, where the force mainly damps the motion, and grows without bound as $\varphi$ approaches $0^\circ$ or $-180^\circ$.  These phases correspond to weakly damped modes, which matter most for flutter.  The predictor requirement, in contrast, depends only weakly on the force phase away from neutral stability.  For the present modes, with force phases from $-19^\circ$ to $-141^\circ$, a \SI{1}{\percent} error requires up to about 1840 steps per cycle with staggered coupling and about 70 with the predictor, whereas the corrector imposes no such limit.  Near neutral stability, the predictor requirement also rises, and the sign-reversal criteria should be used instead: Eq.~\eqref{eq:masked-window} for the staggered scheme and Eq.~\eqref{eq:predictor-neutral} for the predictor.

Near neutral stability, $\zeta_a$ approaches zero, so the sign of the damping matters more than its relative error.  Staggered coupling gives the correct sign unless the one-step delay carries the force phase across $0^\circ$ or $180^\circ$ (Eq.~\eqref{eq:masked-window}) or, with structural damping, across the shifted neutral phases (\ref{app:masked-damping}).  A calculation without load lag eliminates this risk.  Because the predictor and corrector add less than \SI{1.5}{\percent} to the wall time of the present calculations, whose modal structural solve is cheap compared with the flow solve, loosely coupled calculations should use at least the predictor, and preferably the corrector, which is recommended for locating flutter boundaries.

\subsection{Applicability and extensions of the model}
\label{sec:limitations}

The harmonic model applies whenever the motion is close to harmonic over one cycle and the fluid and structural solvers advance to the same time levels, as in the present calculations and in most flutter and forced-response analyses.  Because the one-step delay acts on the transferred load regardless of how the flow produces it, the model also holds for nonlinear flows, such as large shock excursions or stall, with the force phase evaluated at the amplitude of interest.  The Rotor~67 decays, whose force contains a non-harmonic flow oscillation, follow the model (Supplementary Section~S2).  When several structural modes take part in one aeroelastic mode or respond at one forcing frequency, the model applies with the phase of the total generalized force, $\varphi=\arg\sum_i\hat q_i^{*}\hat Q_i$ (\ref{app:multimode}).  Other coupling schemes, such as partially integrated solvers~\citep{Sayma1998,Sayma2000} or schemes with offset time levels~\citep{FarhatLesoinne2000}, can be analysed in the same way by expressing their data exchange as a filter on the load or on the motion.

\section{Conclusions}
\label{sec:conclusions}

Staggered fluid--structure coupling biases the damping obtained from the blade motion, even when the calculation remains stable.  Building on the energy analysis of Piperno and Farhat~\citep{PipernoFarhat2001}, this paper derives a harmonic model that relates the load lag to the damping error, the shift of the flutter boundary and the change in resonant amplitude in closed form.  The relative damping error depends only on the phase advance per time step, $\theta$, and the force phase, $\varphi$ (Eq.~\eqref{eq:force-phase}).  A prescribed-motion calculation provides $\varphi$, so the error can be predicted before any coupled run.  To leading order, the staggered error is $\varepsilon_\zeta\approx-\theta\cot\varphi$, a load predictor reduces it to second order, and a modal corrector removes the one-step load lag.

Free decays of the 10th and 11th Standard Configurations and the NASA Rotor~67 fan verify the model for cascades and for a three-dimensional blade.  Prescribed-motion calculations alone predicted the staggered damping error away from neutral stability to within \SI{0.8}{\percent} of the aerodynamic damping, the signed damping shift near neutral stability to within \SI{0.5}{\percent} and the change in resonant amplitude to within \SI{1.5}{\percent} of the corrector amplitude at every forcing frequency.  At a cut-on IBPA, boundary reflections changed the computed aerodynamic damping, even its sign, but not the accuracy of the coupling-error prediction.  Because the force phase sets the sign of the error, staggered coupling can be unconservative or conservative.  In the present cases, it masked compressor and turbine flutter, produced spurious turbine flutter, lowered the compressor resonant amplitude by \SI{11}{\percent} and raised the turbine amplitude by approximately \SI{13}{\percent}.  The model predicted each of these effects without a staggered calculation.

The results have three practical implications for coupled blade-row calculations.  First, the coupling error resides in the structural response, so convergence of the flow solution and of the aerodynamic damping does not ensure an accurate coupled prediction.  Second, the error is largest for the weakly damped modes that determine the flutter margin.  Third, the time step can be chosen before coupling from the force phase of a prescribed-motion calculation.  Loosely coupled calculations should use at least the predictor, and preferably the corrector, which removes the load lag at an additional cost of less than \SI{1.5}{\percent}.

\appendix

\section{Derivation of the coupling-induced damping error}
\label{app:load-transfer}

\subsection{Transfer functions of the coupling schemes}
\label{app:transfer}

For harmonic motion at angular frequency $\omega$, the generalized aerodynamic force computed at time level $n+1$ is $Q_i^{a,n+1}=\mathrm{Re}(\hat Q e^{\mathrm{i}\omega t_{n+1}})$.  Because $t_n=t_{n+1}-\Delta t$, the force computed at the previous time level is
\begin{equation}
  Q_i^{a,n}=\mathrm{Re}\big(\hat Q e^{-\mathrm{i}\theta}e^{\mathrm{i}\omega t_{n+1}}\big),
  \qquad \theta=\omega\Delta t .
  \label{eq:delayed-force}
\end{equation}
A delay of one time step therefore multiplies the complex force amplitude by $e^{-\mathrm{i}\theta}$, and a delay of two time steps multiplies it by $e^{-2\mathrm{i}\theta}$.  The applied load, $f_i^{n+1}=\mathrm{Re}(\hat f e^{\mathrm{i}\omega t_{n+1}})$, is expressed at the same time level as $Q_i^{a,n+1}$, because the Newmark scheme enforces the equation of motion at the end of each step.  Substituting these forces into Eqs.~\eqref{eq:load-staggered}--\eqref{eq:load-corrector} gives the load amplitudes $\hat f=e^{-\mathrm{i}\theta}\hat Q$ for the staggered scheme, $\hat f=(2e^{-\mathrm{i}\theta}-e^{-2\mathrm{i}\theta})\hat Q$ for the load predictor and $\hat f=\hat Q$ for the modal corrector.  Dividing each load amplitude by $\hat Q$ yields the transfer functions of Eq.~\eqref{eq:coupling-filter}.

\subsection{Cycle work of the discrete load}
\label{app:work-factor}

The factor $S(\theta)$ in Eq.~\eqref{eq:discrete-cycle-work} is obtained by evaluating the work of the applied load over a single time step.  The displacement and the applied load are taken as the real parts of $\hat q e^{\mathrm{i}\omega t}$ and $\hat f e^{\mathrm{i}\omega t}$, respectively, so that $\varphi_f=\arg(\hat f/\hat q)$.  Relative to the midpoint of step $n$, $t_{n+1/2}=t_n+\Delta t/2$, the endpoints $t_n$ and $t_{n+1}$ lie at phase offsets of $-\theta/2$ and $+\theta/2$.  For a harmonic quantity, the mean of its two endpoint values is therefore its midpoint value multiplied by $(e^{-\mathrm{i}\theta/2}+e^{\mathrm{i}\theta/2})/2=\cos(\theta/2)$, and the difference between its endpoint values is its midpoint value multiplied by $e^{\mathrm{i}\theta/2}-e^{-\mathrm{i}\theta/2}=2\mathrm{i}\sin(\theta/2)$.  With $\dot q_i$ given by the real part of $\mathrm{i}\omega\hat q e^{\mathrm{i}\omega t}$ and $\theta=\omega\Delta t$, these two factors give the mean load and the displacement increment of step $n$,
\begin{equation}
  \frac{f_i^n+f_i^{n+1}}{2}=\cos\frac{\theta}{2}\,f_i(t_{n+1/2}),
  \qquad
  q_i^{n+1}-q_i^n=\frac{2\sin(\theta/2)}{\theta}\,\dot q_i(t_{n+1/2})\,\Delta t ,
  \label{eq:midpoint-factors}
\end{equation}
The work of the applied load over the step is therefore
\begin{equation}
  \frac{f_i^n+f_i^{n+1}}{2}\left(q_i^{n+1}-q_i^n\right)
  =S(\theta)\,f_i(t_{n+1/2})\,\dot q_i(t_{n+1/2})\,\Delta t,
  \label{eq:step-work}
\end{equation}
with $S(\theta)=\cos(\theta/2)\cdot2\sin(\theta/2)/\theta=\sin\theta/\theta$.  The product $f_i\dot q_i$ consists of a constant and a term at frequency $2\omega$, and the midpoint rule integrates both exactly over one cycle of $N\ge3$ equally spaced steps.  The sum over one cycle is therefore the exact cycle work, $\pi|\hat q||\hat f|\sin\varphi_f$, multiplied by $S(\theta)$, as stated in Eq.~\eqref{eq:discrete-cycle-work}.  For small $\theta$, $S(\theta)=1-\theta^2/6+O(\theta^4)$.

\subsection{Damping error of the three schemes}
\label{app:error-schemes}

Substituting Eq.~\eqref{eq:load-phase} into Eq.~\eqref{eq:damping-error} gives
\begin{equation}
  \varepsilon_\zeta
  =\frac{\mathrm{Im}(He^{\mathrm{i}\varphi})}{\sin\varphi}-1
  =\mathrm{Re}(H)-1+\mathrm{Im}(H)\cot\varphi ,
  \label{eq:transfer-real-imag}
\end{equation}
which requires $\sin\varphi\ne0$.  With the transfer functions of Eq.~\eqref{eq:coupling-filter}, the exact errors of the three schemes are
\begin{equation}
  \begin{aligned}
    \varepsilon_\zeta^{\mathrm{stag}}
        &= \cos\theta-1-\sin\theta\cot\varphi,\\
    \varepsilon_\zeta^{\mathrm{pred}}
        &= 2(1-\cos\theta)(\cos\theta-\sin\theta\cot\varphi),\\
    \varepsilon_\zeta^{\mathrm{corr}} &= 0 .
  \end{aligned}
  \label{eq:damping-error-schemes}
\end{equation}
Expanding the staggered and predictor errors for small $\theta$ at fixed $\varphi$ gives
\begin{equation}
  \begin{aligned}
    \varepsilon_\zeta^{\mathrm{stag}}
        &= -\theta\cot\varphi-\tfrac12\theta^2+O(\theta^3),\\
    \varepsilon_\zeta^{\mathrm{pred}}
        &= \theta^2-\theta^3\cot\varphi+O(\theta^4).
  \end{aligned}
  \label{eq:error-expansion}
\end{equation}
The first-order staggered term arises because the one-step delay allows the force component in phase with the displacement to do work.  This component adds $-\pi|\hat q||\hat Q|\sin\theta\cos\varphi$ to the continuous cycle work, in agreement with the interface-energy analysis of Piperno and Farhat~\citep{PipernoFarhat2001}.  The phase-dependent predictor term is small relative to $\theta^2$ when $\theta|\cot\varphi|\ll1$.

Near quadrature, the first-order staggered term is small, and the second-order term can determine the sign of the error.  Setting the exact staggered error of Eq.~\eqref{eq:damping-error-schemes} to zero gives $\cot\varphi=-\tan(\theta/2)$, that is, $\varphi=\pm90^\circ+\theta/2$.  On the damped branch, $-180^\circ<\varphi<0^\circ$, staggered coupling underestimates the damping below this crossover and overestimates it above.  For $N=64$, the crossover lies at $-87.2^\circ$.  At $\varphi=-94^\circ$, the first-order estimate gives an error of \SI{-0.7}{\percent}, whereas the exact expression gives \SI{-1.2}{\percent} and the coupled calculation of Section~\ref{sec:ibpa} gives \SI{-1.1}{\percent}.

\subsection{Displacement mismatch of the modal corrector}
\label{app:corrector-gap}

For the modal corrector, $H=1$, so the load-transfer error vanishes for a given displacement history.  In a coupled calculation, however, the fluid mesh follows the predicted rather than the corrected displacement.  The difference is obtained by comparing two Newmark updates that start from the same state: the predicted update uses the extrapolated load $\tilde f_i^{n+1}$, and the corrected update uses the computed fluid force $Q_i^{a,n+1}$.  To leading order, the two displacements differ by
\begin{equation}
  \tilde q_i^{n+1}-q_i^{n+1}
  \approx \frac{\beta\Delta t^2}{m_i}
           \left(\tilde f_i^{n+1}-Q_i^{a,n+1}\right).
  \label{eq:corrector-gap}
\end{equation}
At the natural frequency, $\beta\Delta t^2/m_i=\theta^2/(4K_i)$ for the average-acceleration scheme, and the extrapolated load differs from the computed force by the fraction $|H_{\mathrm{pred}}-1|=4\sin^2(\theta/2)$ of the force amplitude.  Relative to the vibration amplitude, the displacement difference is therefore approximately $\theta^4\chi/4$ for small $\theta$, with $\chi$ of Eq.~\eqref{eq:chi}.  This fraction is $5\times10^{-6}$ in the calculations of Section~\ref{sec:torsion-flutter}.  Because $H_{\mathrm{pred}}-1=4\sin^2(\theta/2)e^{-\mathrm{i}\theta}$ (Eq.~\eqref{eq:predictor-transfer}), the displacement difference lags the computed force by $\theta$.  The computed force does work only on the component of the difference in quadrature with the force, which is the fraction $\sin\theta$ of the difference.  The relative damping error of the corrector is therefore approximately $\theta^5\chi/(4|\sin\varphi|)$.  For the compressor torsion mode at $N=32$, this estimate gives \SI{2.2e-4}{\percent}, compared with the measured value of \SI{1.9e-4}{\percent} (Section~\ref{sec:decay}).

\subsection{Response involving several structural modes}
\label{app:multimode}

When several structural modes take part in an aeroelastic mode of frequency $\omega$, all generalized forces are delayed by the same time step.  The coupling scheme therefore multiplies each of them by the same transfer function $H$.  With $\varphi_i=\arg(\hat Q_i/\hat q_i)$, the continuous cycle work summed over the modes, which is the quantity measured by Eq.~\eqref{eq:measured-damping}, becomes
\begin{equation}
  \sum_i \pi|H|\,|\hat q_i||\hat Q_i|\sin(\varphi_i+\arg H)
  =\pi|H|\,\mathrm{Im}\Big(e^{\mathrm{i}\arg H}\sum_i\hat q_i^{*}\hat Q_i\Big).
  \label{eq:multimode-work}
\end{equation}
Writing $\sum_i\hat q_i^{*}\hat Q_i=R\,e^{\mathrm{i}\varphi}$ reduces Eq.~\eqref{eq:multimode-work} to the single-mode form $\pi|H|R\sin(\varphi+\arg H)$.  Equations~\eqref{eq:damping-error} and~\eqref{eq:error-leading} therefore remain valid with
\begin{equation}
  \varphi=\arg\sum_i\hat q_i^{*}\hat Q_i,
  \label{eq:multimode-phase}
\end{equation}
which is the phase of the total generalized force relative to the motion.  Because the derivation uses only the harmonic forces, it includes any aerodynamic coupling between the modes.  A response that contains several aeroelastic modes at different frequencies is a superposition of such modes, each with its own $\theta=\omega\Delta t$ and $\varphi$.

\section{Damping shifts and flutter boundaries for harmonic motion}
\label{app:flutter-shift}

\subsection{Damping shift and reversal intervals}
\label{app:shift-dimensional}

For the staggered scheme, $|H|=1$ and $\varphi_f=\varphi-\theta$, so that Eq.~\eqref{eq:shift-general} gives $\delta_{\mathrm{stag}}=\sin\varphi-\sin(\varphi-\theta)$.  The identity $\sin a-\sin b=2\cos\frac{a+b}{2}\sin\frac{a-b}{2}$ then gives the first expression of Eq.~\eqref{eq:shift-exact}.  For the load predictor, the transfer function of Eq.~\eqref{eq:coupling-filter} can be rearranged as
\begin{equation}
  H_{\mathrm{pred}}
  =1-\left(1-e^{-\mathrm{i}\theta}\right)^2
  =1+4\sin^2(\theta/2)\,e^{-\mathrm{i}\theta},
  \label{eq:predictor-transfer}
\end{equation}
so that $|H|\sin\varphi_f=\mathrm{Im}(He^{\mathrm{i}\varphi})=\sin\varphi+4\sin^2(\theta/2)\sin(\varphi-\theta)$.  Substitution into Eq.~\eqref{eq:shift-general} gives the second expression of Eq.~\eqref{eq:shift-exact}.

Multiplying the normalized staggered shift of Eq.~\eqref{eq:shift-exact} by $\chi/2$ gives the shift in dimensional form, together with its first-order approximation in $\theta$,
\begin{equation}
  \zeta_s-\zeta_a
    = \frac{\chi}{2}\big[\sin\varphi-\sin(\varphi-\theta)\big]
    \approx \frac{\theta|\hat Q|\cos\varphi}{2K_i|\hat q|}.
  \label{eq:damping-shift}
\end{equation}
Unlike the relative error, this approximation remains finite as $\sin\varphi$ approaches zero.  Two corrections apply when the shift is evaluated from coupled calculations, as in Fig.~\ref{fig:coupling-ibpa}.  First, the work is evaluated from discrete samples in Eq.~\eqref{eq:measured-damping}, so that the normalized shift becomes $\delta_d=S(\theta)\delta$.  At $N=64$, $S(\theta)$ differs from unity by \SI{0.16}{\percent}.  Second, when the vibration frequency differs from the natural frequency by the ratio $r$, the mean modal energy replaces the factor $2K_i$ in the normalization by $(1+r^2)K_i$ (Section~\ref{sec:torsion-flutter}).

For the load predictor, the applied work is proportional to $\mathrm{Im}(H_{\mathrm{pred}}e^{\mathrm{i}\varphi})=2\sin(\varphi-\theta)-\sin(\varphi-2\theta)$.  The intervals corresponding to those of Eq.~\eqref{eq:masked-window} are therefore bounded by the zeros of this expression.  The zero near $0^\circ$ satisfies
\begin{equation}
  \tan\varphi=
  \frac{2\sin\theta(1-\cos\theta)}{2\cos\theta-\cos(2\theta)}.
  \label{eq:predictor-neutral}
\end{equation}
For small $\theta$, the right-hand side is approximately $\theta^3$, so each predictor interval has a width of about $\theta^3$ radians, compared with $\theta$ for the staggered scheme.

\subsection{Masked flutter with and without structural damping}
\label{app:masked-damping}

Without structural damping, the staggered scheme masks flutter in the first interval of Eq.~\eqref{eq:masked-window}, $0<\varphi<\theta$, where Eq.~\eqref{eq:damping-chi} gives $\zeta_a=-(\chi/2)\sin\varphi$.  Provided that the time step is small enough for $\sin\varphi$ to increase throughout this interval, the most negative damping that can be masked is approached at $\varphi=\theta$, which gives the band
\begin{equation}
  -\frac{\chi}{2}\sin\theta<\zeta_a<0.
  \label{eq:masked-band}
\end{equation}
The phase interval therefore has width $\theta$ for any modal mass, whereas the damping band is narrow when the aerodynamic force is small relative to the structural restoring force.  For a force nearly in phase with the displacement, the aerodynamic stiffness lowers the vibration frequency, and $\chi\approx 1-r^2$.

With viscous structural damping $\zeta_i$, the structure dissipates $2\pi r\zeta_i K_i|\hat q|^2$ per cycle at the vibration frequency $\omega=r\omega_i$, whereas the fluid force supplies $\pi|\hat Q||\hat q|\sin\varphi$.  The computed fluid force therefore predicts growth when $\sin\varphi>2r\zeta_i/\chi$, whereas the staggered load predicts growth when $\sin(\varphi-\theta)>2r\zeta_i/\chi$.  If $2r\zeta_i<\chi$, the computed force has two neutral phases, $\varphi_c$ and $180^\circ-\varphi_c$.  Provided that $\theta<180^\circ-2\varphi_c$, the staggered scheme masks flutter in the interval
\begin{equation}
  \varphi_c<\varphi<\varphi_c+\theta,\qquad
  \sin\varphi_c=\frac{2r\zeta_i}{\chi},
  \label{eq:masked-window-damped}
\end{equation}
and falsely predicts flutter in the interval of the same width that begins at $180^\circ-\varphi_c$, with phases taken modulo $360^\circ$.  If $\sin\varphi$ increases across the first interval and the mode vibrates at its structural frequency ($r=1$), the corresponding band of total damping is
\begin{equation}
  -\tfrac{\chi}{2}
   \big[\sin(\varphi_c+\theta)-\sin\varphi_c\big]
     <\zeta_i+\zeta_a<0.
  \label{eq:damped-masked-band}
\end{equation}
For small $\theta$, its width is approximately $\tfrac{\theta}{2}\sqrt{\chi^2-4\zeta_i^2}$.  The band narrows as $\zeta_i$ approaches $\chi/2$, and $\zeta_i=0$ recovers Eqs.~\eqref{eq:masked-window} and~\eqref{eq:masked-band}.

\section*{CRediT authorship contribution statement}
\textbf{Guorong Gao:} Writing -- original draft, Visualization, Validation, Investigation, Formal analysis, Data curation.
\textbf{Siying Zhou:} Writing -- review \& editing, Validation, Investigation.
\textbf{Rui Wang:} Writing -- review \& editing, Software, Investigation.
\textbf{Hui Xu:} Writing -- review \& editing, Resources, Investigation.
\textbf{Feng Wang:} Writing -- review \& editing, Writing -- original draft, Supervision, Software, Project administration, Methodology, Funding acquisition, Formal analysis, Conceptualization.

\section*{Declaration of competing interest}
{The authors declare that they have no known competing financial interests or personal relationships that could have appeared to influence the work reported in this paper.}

\section*{Data availability}
The data that support the findings of this study are openly available in Zenodo at \url{https://doi.org/10.5281/zenodo.24886040}.

\section*{Acknowledgements}
This work was supported by the National Natural Science Foundation of China (Grant No.~52676298).

\bibliographystyle{elsarticle-num}
\bibliography{references}

\end{document}


\maketitle

This document gives the settings, convergence checks and data that support the main paper.  Equation, section, figure and table numbers without the prefix S refer to the main paper.

\section{Run conditions and numerical convergence}
\label{supp:runs}

The mesh labels used in this supplement denote cells per blade passage.  C0, C1 and C2 are the coarse, medium and fine compressor meshes, with \num{22320}, \num{36711} and \num{79149} cells, and C3 extends C0 to inlet and exit boundaries 15 chords from the blade, with \num{29160} cells.  T1 and T2 are the medium and fine turbine meshes, with \num{22432} and \num{81344} cells, and T3 extends T1 to 15 chords, with \num{26912} cells.  R1 and R2 are the medium and fine Rotor~67 meshes, with \num{583382} and \num{846432} cells.  Multi-passage domains repeat the passage mesh.

Table~\ref{tab:runs} lists the coupled calculations of the main paper, Table~\ref{tab:mesh} the mesh-sensitivity and inner-iteration checks, and Table~\ref{tab:torsion-flutter} the near-flutter calculations of the compressor torsion mode.

\begin{table}[htbp]
  \centering
  \small
  \caption{Coupled calculations.  Sec.: section of the main paper that uses the runs.  Pass.: blade passages in the domain.  Mesh: labels defined at the start of this section.  Iter.: pseudo-time iterations $\times$ Jacobi sweeps.  Schemes: S staggered, P predictor, C corrector.  $^{*}$Seven of the 22 rigid-mode runs use only C.  $^{\dagger}$The runs at $N=64$ are counted in the row above.  Non-reflecting: 15-chord meshes with non-reflecting inlet and exit.  Rigid modes: turbine torsion about shifted axes.}
  \label{tab:runs}
  \footnotesize
  \setlength{\tabcolsep}{1.8pt}
  \begin{tabular*}{\linewidth}{@{\extracolsep{\fill}}llcccrrrcr@{}}
    \toprule
    Calculation & Sec. & IBPA & Pass. & Mesh & $N$ & Cycles & Iter. & Schemes & Runs \\
    \midrule
    \multicolumn{9}{l}{\textit{10th Standard Configuration (compressor cascade), torsion}} & 103 \\
    Free decay, $k=0.5$ & \ref{M-sec:ibpa} & four & 1--4 & C1 & 64 & 20 & $160\times10$ & SPC & 12 \\
    \quad time step & \ref{M-sec:decay} & $0^\circ$ & 1 & C1 & 32--256 & 20 & $160\times10$ & SPC$^{\dagger}$ & 9 \\
    \quad inner iterations & \ref{M-sec:ibpa} & $90^\circ$ & 4 & C1 & 64 & 20 & ${\le}480\times10$ & SC & 3 \\
    Non-reflecting & \ref{M-sec:reflection} & $0^\circ$ & 1 & C3 & 64 & 48 & $40\times10$ & SPC & 6 \\
    Flutter search & \ref{M-sec:torsion-flutter} & three & 2--4 & C1 & 64 & 20 & $320\times10$ & C & 15 \\
    \quad near boundary & \ref{M-sec:torsion-flutter} & $90^\circ$ & 4 & C1 & 64 & 15 & $320\times10$ & SPC & 14 \\
    \quad inner iterations & \ref{M-sec:torsion-flutter} & $90^\circ$ & 4 & C1 & 64 & 15 & ${\le}640\times10$ & SC & 5 \\
    \quad refined step & \ref{M-sec:torsion-flutter} & $90^\circ$ & 4 & C1 & 128, 256 & 15 & $320\times10$ & C & 4 \\
    \quad fine mesh & \ref{M-sec:torsion-flutter} & $90^\circ$ & 4 & C2 & 64 & 15 & ${\le}640\times10$ & SC & 5 \\
    \quad opposite wave & \ref{M-sec:torsion-flutter} & $-90^\circ$ & 4 & C1 & 64 & 15 & $320\times10$ & C & 4 \\
    \quad lower $k_s$ & \ref{M-sec:torsion-flutter} & $180^\circ$ & 2 & C1 & 64 & 15 & $320\times10$ & C & 4 \\
    Forced response & \ref{M-sec:forced} & $0^\circ$ & 1 & C1 & 64 & 60 & $40\times10$ & SPC & 21 \\
    \quad inner iterations & \ref{M-sec:forced} & $0^\circ$ & 1 & C1 & 64 & 60 & $160\times10$ & C & 1 \\
    \midrule
    \multicolumn{9}{l}{\textit{11th Standard Configuration (turbine cascade), bending}} & 114 \\
    Time-step study & \ref{M-sec:decay} & $0^\circ$ & 1 & T1 & 64--400 & 20 & $160\times10$ & SPC & 12 \\
    \quad amplitude $\times\tfrac{1}{2}$, $\times2$ & \ref{M-sec:decay} & $0^\circ$ & 1 & T1 & 64 & 20 & $40\times10$ & SPC & 6 \\
    \quad fine mesh & \ref{M-sec:decay} & $0^\circ$ & 1 & T2 & 64 & 20 & $160\times10$ & SPC & 3 \\
    \quad inner iterations & \ref{M-sec:decay} & $0^\circ$ & 1 & T1 & 64 & 20 & $320\times10$ & C & 1 \\
    IBPA sweep & \ref{M-sec:ibpa} & eight & 2--8 & T1 & 64 & 20 & $40\times10$ & SPC & 24 \\
    \quad finer step & \ref{M-sec:ibpa} & eight & 2--8 & T1 & 200 & 20 & $30\times5$ & S & 8 \\
    Non-reflecting & \ref{M-sec:reflection} & $0^\circ$ & 1 & T3 & 64 & 48 & $40\times10$ & SPC & 6 \\
    \quad spurious flutter & \ref{M-sec:torsion-flutter} & $0^\circ$ & 1 & T3 & 40, 64 & 48 & $160\times10$ & SC & 4 \\
    \quad inner iterations & \ref{M-sec:torsion-flutter} & $0^\circ$ & 1 & T3 & 64 & 48 & $320\times10$ & C & 1 \\
    Rigid modes & \ref{M-sec:torsion-flutter} & $0^\circ$ & 1 & T1 & 64 & 20 & $160\times10$ & SPC$^{*}$ & 22 \\
    \quad six frequencies & \ref{M-sec:torsion-flutter} & $0^\circ$ & 1 & T1 & 64 & 20 & $40\times10$ & C & 6 \\
    Forced response & \ref{M-sec:forced} & $180^\circ$ & 2 & T1 & 64 & 60 & $40\times10$ & SPC & 21 \\
    \midrule
    \multicolumn{9}{l}{\textit{NASA Rotor 67 (fan rotor), first flap mode}} & 15 \\
    Time-step study & \ref{M-sec:decay} & $0^\circ$ & 1 & R1 & 32--128 & 12 & $160\times10$ & SPC & 9 \\
    \quad fine mesh & \ref{M-sec:decay} & $0^\circ$ & 1 & R2 & 64 & 12 & $160\times10$ & SPC & 3 \\
    \quad inner iterations & \ref{M-sec:decay} & $0^\circ$ & 1 & R1 & 64 & 12 & $40\times10$ & SPC & 3 \\
    \midrule
    \multicolumn{9}{l}{Total} & 232 \\
    \bottomrule
  \end{tabular*}
\end{table}

\begin{table}[htbp]
  \centering
  \small
  \caption{Mesh and inner-iteration sensitivity.  (a) Production and refined meshes, $N=64$: corrector $\zeta_a$, force phase and staggered error $\varepsilon_\zeta$ (\%), measured and from Eq.~\eqref{M-eq:damping-error}.  For the torsion mode, the table also gives the neutral frequency and the results at $k_s=0.185$ (320 iterations on C1, 480 on C2).  (b) Torsion-mode damping against the number of pseudo-time iterations.}
  \label{tab:mesh}
  \setlength{\tabcolsep}{3pt}
  \begin{tabular}{lrrrr}
    \toprule
    \multicolumn{5}{l}{(a) Mesh} \\
    \midrule
    & \multicolumn{2}{c}{Production} & \multicolumn{2}{c}{Refined} \\
    \cmidrule(lr){2-3}\cmidrule(lr){4-5}
    11th SC, $\mathrm{IBPA}=0^\circ$: mesh & \multicolumn{2}{r}{T1} & \multicolumn{2}{r}{T2} \\
    \quad $\zeta_a\times10^4$, $\varphi$ & 0.984 & $-52.2^\circ$ & 0.972 & $-52.0^\circ$ \\
    \quad staggered $\varepsilon_\zeta$: meas./model & 7.10 & 7.11 & 7.15 & 7.17 \\
    Rotor 67: mesh & \multicolumn{2}{r}{R1} & \multicolumn{2}{r}{R2} \\
    \quad $\zeta_a\times10^3$, $\varphi$ & 2.031 & $-26.4^\circ$ & 2.010 & $-26.3^\circ$ \\
    \quad staggered $\varepsilon_\zeta$: meas./model & 19.1 & 19.3 & 19.9 & 19.4 \\
    10th SC torsion: mesh & \multicolumn{2}{r}{C1} & \multicolumn{2}{r}{C2} \\
    \quad neutral $k$, stability analysis, $H=1$ & \multicolumn{2}{r}{0.1672} & \multicolumn{2}{r}{0.1668} \\
    \quad $k_s=0.185$: $\zeta_s\times10^3$, corrector/staggered & $-8.60$ & $+13.57$ & $-9.55$ & $+12.96$ \\
    \quad staggered $\delta$: meas./model & 0.0790 & 0.0790 & 0.0785 & 0.0785 \\
    \midrule
    \multicolumn{5}{l}{(b) Pseudo-time iterations, torsion mode ($\times10^3$)} \\
    \midrule
    Iterations & 320 & 480 & 640 & \\
    \quad prescribed $\zeta_a$, $k=0.165$, production mesh C1 & $-0.815$ & $-0.816$ & & \\
    \quad corrector $\zeta_s$, $k_s=0.185$, production mesh C1 & $-8.60$ & $-8.78$ & $-8.81$ & \\
    \quad prescribed $\zeta_a$, $k=0.165$, refined mesh C2 & $-0.728$ & $-0.740$ & & \\
    \quad corrector $\zeta_s$, $k_s=0.185$, refined mesh C2 & $-7.96$ & $-9.55$ & $-9.74$ & \\
    \bottomrule
  \end{tabular}
\end{table}

\begin{table}[htbp]
  \centering
  \small
  \caption{Compressor torsion mode at four unstable operating points, $\mathrm{IBPA}=90^\circ$, $N=64$.  $k_s$, $k$: structural and vibration reduced frequencies, $r=k/k_s$.  $\zeta_s$: damping from blade motion.  Last three columns: fluid-work damping $\zeta_a$ and normalized shift $\delta$ of the staggered runs, measured and from Eq.~\eqref{M-eq:shift-exact} multiplied by $S(\theta)$.}
  \label{tab:torsion-flutter}
  \setlength{\tabcolsep}{2.5pt}
  \begin{tabular}{rrrrrrrrrrr}
    \toprule
    & & & \multicolumn{2}{c}{$\varphi$} & \multicolumn{3}{c}{$\zeta_s\times10^3$} & \multicolumn{3}{c}{Staggered} \\
    \cmidrule(lr){4-5}\cmidrule(lr){6-8}\cmidrule(lr){9-11}
    $k_s$ & $k$ & $r$ & Corr. & Stag. & Corr. & Pred. & Stag. & $\zeta_a\times10^3$ & $\delta$ meas. & model \\
    \midrule
    0.195 & 0.162 & 0.831 & $+0.5^\circ$ & $+0.2^\circ$ & $-1.89$  & $-1.89$  & $+17.3$ & $+2.4$ & 0.0813 & 0.0814 \\
    0.190 & 0.156 & 0.820 & $+1.1^\circ$ & $+0.9^\circ$ & $-4.89$  & $-4.91$  & $+15.7$ & $-0.1$ & 0.0803 & 0.0803 \\
    0.185 & 0.149 & 0.807 & $+1.9^\circ$ & $+1.6^\circ$ & $-8.60$  & $-8.65$  & $+13.6$ & $-3.2$ & 0.0790 & 0.0790 \\
    0.180 & 0.143 & 0.793 & $+2.6^\circ$ & $+2.4^\circ$ & $-13.25$ & $-13.35$ & $+10.7$ & $-7.1$ & 0.0777 & 0.0777 \\
    \bottomrule
  \end{tabular}
\end{table}

\paragraph{Structural integrator}
The modal integrator reproduces the response of a damped oscillator to a constant load ($m=1$, $K=100$, $c=1$, damping ratio 0.05).  With 16 to 126 steps per natural period, the root-mean-square errors in displacement, velocity and acceleration converge at observed orders of 1.96 to 2.03 and fall below $2\times10^{-3}$ at the smallest step.

\paragraph{Initial conditions and modal parameters}
The single-passage time-step study of the 11th Standard Configuration uses unit modal mass and an initial amplitude of \SI{0.35}{\percent} of the chord, and halving or doubling this amplitude changes the aerodynamic damping by \SI{0.17}{\percent}.  The three rotor modes, at \SIlist{533.8;1237.3;1754.5}{Hz}, have unit modal mass, and the first is started with a tip amplitude of \SI{0.25}{mm}.  The torsion mode of the 10th Standard Configuration vibrates at \SI{18.92}{Hz} with an initial amplitude of \SI{0.01}{rad}, and its aerodynamic damping ratio at $k=0.5$ on mesh C1 is 0.56 to \SI{1.30}{\percent}.

In the forced-response calculations, the compressor modal mass is reduced to \SI{2}{kg.m^2}, which raises the aerodynamic damping ratio to \SI{2.2}{\percent} so that the start-up transient decays within the run.  The relative coupling error depends only on $\varphi$ and $\theta$ (Eq.~\eqref{M-eq:damping-error}), so this choice leaves the comparison of the schemes unchanged.  The turbine bending mode is forced at $\mathrm{IBPA}=180^\circ$ on the two-passage mesh with modal mass 0.1, where it vibrates at \SI{215.2}{Hz} in free decay with an aerodynamic damping ratio of \SI{1.44}{\percent}.  Each cascade is forced for 60 periods at seven frequencies, from 17.6 to \SI{19.1}{Hz} and from 209.0 to \SI{221.4}{Hz}.  The force amplitudes, $F=12$ and 1.4 in modal units, give resonant amplitudes of about \SI{0.01}{rad} and \SI{2.7e-4}{m}, those of the prescribed-motion calculations and of the free decays, so the response stays in the same linear range.

For a blade mode $\vect{\phi}$, the displacement on passage $p=0,\ldots,n_p-1$ is $[q_c(t)\cos(p\sigma)+q_s(t)\sin(p\sigma)]\vect{\phi}$, where the two coordinates have equal modal mass and stiffness and $n_p\sigma$ is a multiple of $2\pi$.  The choice $q_c=A\sin\omega t$ and $q_s=A\cos\omega t$ gives $A\sin(\omega t+p\sigma)\vect{\phi}$, which fixes the sign of $\sigma$.  At $0^\circ$ and $180^\circ$ one coordinate suffices, and at other angles the two coordinates also carry the oppositely travelling wave, which the start of a calculation can excite.

The multi-passage turbine calculations use the modal mass, frequency and initial modal velocity of the single-passage study, and the $0^\circ$ case is repeated on the two-passage domain.  Each standing-wave coordinate has unit modal mass, while its generalized force sums over all blades, so the absolute damping scales with $\sum_p\cos^2(p\sigma)$, which is 2 for the two- and four-passage domains and 4 for the eight-passage ones.  The damping error is a ratio and does not depend on this factor.  For the torsion mode of the 10th Standard Configuration, each coordinate carries a modal mass of \SI{8}{kg.m^2} times $\sum_p\cos^2(p\sigma)$.  The Rotor~67 decay starts from a steady solution at an exit static pressure of \SI{104.7}{kPa}, whose inlet and exit mass flows have converged to four significant digits, and the second and third modes remain below \SI{0.5}{\percent} of the amplitude of the first.

\paragraph{Prescribed-motion damping}
The work $W_a$ in Eq.~\eqref{M-eq:damping-coefficient} is that of the fluctuating part of the generalized force, $Q-\bar Q$.  The Newmark integration lengthens the prescribed period by a fraction $(2\pi/N)^2/12$, so the steady load $\bar Q$ would otherwise add a spurious work $\bar Q\,(q_{\mathrm{end}}-q_{\mathrm{start}})$ per cycle.  This term cancels between passages at nonzero IBPA, and at $0^\circ$ it would change $\Xi$ by up to 0.01 in the compressor and 0.17 in the turbine.  In the compressor, torsion is about the mid-chord point $(x/c,y/c)=(0.5,0.05)$, $p_{t1}-p_1=\SI{39.22}{kPa}$, and the IBPA sweeps of Fig.~\ref{M-fig:tenth_damping} use 30 pseudo-time iterations of five Jacobi sweeps per step on mesh C0 and 120 on C1 and C2.  Damping is averaged over the last two cycles once $\Xi$ changes by less than \num{1e-3} per cycle in the compressor and by less than 0.002 or \SI{0.5}{\percent} in the turbine, which takes six cycles on the original meshes and up to 100 on the extended meshes of Section~\ref{supp:reflection}.
The force phase $\varphi$ of Eq.~\eqref{M-eq:force-phase} is taken from the same cycles: the cycle work and the cycle integral of $\omega Qq$ equal $\pi|\hat q||\hat Q|\sin\varphi$ and $\pi|\hat q||\hat Q|\cos\varphi$, respectively.  On the medium compressor mesh C1, the IBPA sweeps of Fig.~\ref{M-fig:tenth_damping} give
\begin{center}
  \small
  \begin{tabular}{lrrrrrrrr}
    \toprule
    IBPA & $-135^\circ$ & $-90^\circ$ & $-45^\circ$ & $0^\circ$ & $45^\circ$ & $90^\circ$ & $135^\circ$ & $180^\circ$ \\
    \midrule
    $\varphi$, bending & $-98.6^\circ$ & $-99.3^\circ$ & $-96.6^\circ$ & $-88.3^\circ$ & $-85.2^\circ$ & $-84.9^\circ$ & $-94.1^\circ$ & $-96.7^\circ$ \\
    $\varphi$, torsion & $-45.3^\circ$ & $-50.1^\circ$ & $-46.6^\circ$ & $-35.8^\circ$ & $-27.1^\circ$ & $-18.7^\circ$ & $-26.1^\circ$ & $-35.5^\circ$ \\
    \bottomrule
  \end{tabular}
\end{center}
The coarse and fine meshes C0 and C2 give phases within $2.1^\circ$ of these values.

\paragraph{Mesh checks}
Table~\ref{tab:mesh}(a) repeats each case on a refined mesh, with 3.6 times as many cells for the turbine and 1.45 times for Rotor~67.  On both turbine meshes, the staggered and predictor errors agree with the model to within \SI{0.02}{\percent} of the aerodynamic damping.  On the refined rotor mesh, the staggered error lies within the spread over averaging windows reported in Section~\ref{supp:decay}.  The torsion mode is discussed in Section~\ref{M-sec:torsion-flutter}.

\paragraph{Harmonic fit}
The modal displacement and the generalized force of each free decay are fitted separately by least squares with $a+bt+c\cos\omega t+d\sin\omega t$.  The constant and linear terms absorb the mean value and slow drift, the harmonic terms give the complex amplitude $c-\mathrm{i}d$, and the force phase is the argument of $\hat Q/\hat q$.  Displacement and force decay at the same rate, so the decay leaves this ratio unchanged.  Repeating the fit over each cycle measures the force content outside the vibration harmonic as $\sqrt{2}$ times the root-mean-square residual relative to the harmonic amplitude.  This ratio is at most \SI{11}{\percent} in the cascades, below \SI{0.7}{\percent} near the torsion flutter boundary and 5 to \SI{12}{\percent} in the rotor, mainly because of the non-growing flow oscillation in Fig.~\ref{fig:r67-history}, and the measured errors follow the harmonic model throughout (Tables~\ref{tab:coupling-error}--\ref{tab:tenth-decay}).

\paragraph{Inner iterations}
Forty pseudo-time iterations of ten Jacobi sweeps keep the generalized force free of growing high-frequency oscillations, and further iterations refine the aerodynamic damping.  Doubling the iterations from 160 to 320 changes $\zeta_a$ by \SI{-0.03}{\percent} on the compressor production mesh C1 at $\mathrm{IBPA}=90^\circ$ and by \SI{0.01}{\percent} on the turbine production mesh T1.  Runs with 40 and 160 iterations agree in $\zeta_a$ and $\varphi$ to within \SI{3.5}{\percent} and $1.6^\circ$ on T1 at $\mathrm{IBPA}=0^\circ$, and to within \SI{0.8}{\percent} and $0.7^\circ$ on Rotor~67 at $N=64$.  The model uses the force phase of each run, so these differences leave the comparison of the coupling schemes unchanged.  Near phase or antiphase, where a phase change of $1.6^\circ$ can reverse the predicted stability, the turbine flutter calculations use 160 iterations, and Table~\ref{tab:mesh}(b) gives the convergence near the compressor flutter boundary.  The staggered IBPA calculations at $N=200$ use 30 iterations of five sweeps.

\FloatBarrier
\section{Time-step and phase comparisons}
\label{supp:decay}

This section lists the measured and modelled errors behind Sections~\ref{M-sec:decay}--\ref{M-sec:prediction} of the main paper.  Table~\ref{tab:coupling-error} gives the time-step errors of both cascades (Fig.~\ref{M-fig:coupling-timestep}), and Table~\ref{tab:ibpa} the turbine errors over the IBPA (Fig.~\ref{M-fig:coupling-ibpa}).  Table~\ref{tab:apriori} gives the staggered errors predicted before coupling, plotted in Fig.~\ref{M-fig:apriori}.  Halving or doubling the initial vibration amplitude in the time-step study changes the damping error of each scheme by at most \SI{0.02}{\percent} of the aerodynamic damping.

\begin{table}
  \centering
  \small
  \caption{Damping error $\varepsilon_\zeta=\zeta_s/\zeta_a-1$ (\%) of the free decays at $\mathrm{IBPA}=0^\circ$, measured and from Eq.~\eqref{M-eq:damping-error} at the measured $\varphi$.  Last column: time-step error of $\zeta_a$ relative to its extrapolation $\zeta_a^0$ to zero time step.  For the compressor, whose $\zeta_a$ changes by less than \SI{0.1}{\percent} from $N=64$ to 256, the error is relative to $N=256$.}
  \label{tab:coupling-error}
  \setlength{\tabcolsep}{4pt}
  \begin{tabular}{rrrrrrrr}
    \toprule
    & & \multicolumn{2}{c}{Staggered} & \multicolumn{2}{c}{Predictor} & Corrector & Flow \\
    \cmidrule(lr){3-4}\cmidrule(lr){5-6}
    $N$ & $\varphi$ & meas. & model & meas. & model & meas. & $\zeta_a/\zeta_a^{0}-1$ \\
    \midrule
    \multicolumn{8}{l}{\textit{11th Standard Configuration, bending}} \\
    64  & $-52.2^\circ$ & 7.10 & 7.11 & 1.03 & 1.03 & $-2\times10^{-4}$ & 4.5 \\
    100 & $-51.4^\circ$ & 4.82 & 4.81 & 0.41 & 0.41 & $2\times10^{-4}$ & 3.0 \\
    200 & $-50.6^\circ$ & 2.52 & 2.53 & 0.101 & 0.101 & $-5\times10^{-4}$ & 1.4 \\
    400 & $-50.4^\circ$ & 1.29 & 1.29 & 0.024 & 0.025 & $-5\times10^{-4}$ & 0.7 \\
    \midrule
    \multicolumn{8}{l}{\textit{10th Standard Configuration, torsion, $k=0.5$}} \\
    32  & $-37.2^\circ$ & 24.20 & 23.82 & 4.62 & 4.76 & $2\times10^{-4}$ & $-1.2$ \\
    64  & $-36.4^\circ$ & 13.00 & 12.83 & 1.06 & 1.09 & $2\times10^{-6}$ & $-0.1$ \\
    128 & $-36.0^\circ$ & 6.71 & 6.63 & 0.249 & 0.257 & $-6\times10^{-6}$ & 0.0 \\
    256 & $-35.9^\circ$ & 3.40 & 3.37 & 0.060 & 0.062 & $-3\times10^{-7}$ & 0 \\
    \bottomrule
  \end{tabular}
\end{table}

\begin{table}
  \centering
  \small
  \caption{Damping error $\varepsilon_\zeta$ (\%) of the 11th Standard Configuration over the IBPA, measured and from Eq.~\eqref{M-eq:damping-error} at the measured $\varphi$, $N=64$ unless stated otherwise.  The $N=200$ runs use 30 iterations of five sweeps and their own $\varphi$.  The corrector error is below $10^{-4}$\,\%.  The $N=64$ runs use 40 pseudo-time iterations, and the $0^\circ$ case is computed on the two-passage domain, so its values differ slightly from those of Table~\ref{tab:coupling-error}, which uses 160 iterations on one passage.  The model follows both.  Prescribed: force phase of prescribed-motion calculations matching the coupled runs, used in Table~\ref{tab:apriori}.}
  \label{tab:ibpa}
  \setlength{\tabcolsep}{4pt}
  \begin{tabular}{rrrrrrrrr}
    \toprule
    & \multicolumn{2}{c}{$\varphi$} & \multicolumn{2}{c}{Staggered} & \multicolumn{2}{c}{Predictor} & \multicolumn{2}{c}{Staggered, $N=200$} \\
    \cmidrule(lr){2-3}\cmidrule(lr){4-5}\cmidrule(lr){6-7}\cmidrule(lr){8-9}
    IBPA & coupled & prescr. & meas. & model & meas. & model & meas. & model \\
    \midrule
    $0^\circ$ & $-50.0^\circ$ & $-50.1^\circ$ & 7.75 & 7.73 & 1.05 & 1.04 & 2.68 & 2.68 \\
    $45^\circ$ & $-94.0^\circ$ & $-94.1^\circ$ & $-1.14$ & $-1.17$ & 0.95 & 0.95 & $-0.14$ & $-0.15$ \\
    $90^\circ$ & $-126.5^\circ$ & $-126.6^\circ$ & $-7.68$ & $-7.75$ & 0.89 & 0.89 & $-2.10$ & $-2.12$ \\
    $-45^\circ$ & $-129.8^\circ$ & $-129.7^\circ$ & $-8.42$ & $-8.66$ & 0.87 & 0.88 & $-2.25$ & $-2.32$ \\
    $135^\circ$ & $-136.0^\circ$ & $-136.1^\circ$ & $-10.67$ & $-10.65$ & 0.87 & 0.86 & $-3.11$ & $-3.11$ \\
    $180^\circ$ & $-140.0^\circ$ & $-140.1^\circ$ & $-12.16$ & $-12.16$ & 0.85 & 0.85 & $-3.52$ & $-3.53$ \\
    $-135^\circ$ & $-140.6^\circ$ & $-140.7^\circ$ & $-12.43$ & $-12.40$ & 0.85 & 0.84 & $-3.55$ & $-3.54$ \\
    $-90^\circ$ & $-140.7^\circ$ & $-140.8^\circ$ & $-12.33$ & $-12.46$ & 0.85 & 0.84 & $-3.46$ & $-3.50$ \\
    \bottomrule
  \end{tabular}
\end{table}

\begin{table}[htbp]
  \centering
  \small
  \caption{Staggered damping error $\varepsilon_\zeta$ (\%) at $N=64$ (Fig.~\ref{M-fig:apriori}): measured, and predicted before coupling from the prescribed-motion force phase of Tables~\ref{tab:ibpa} and~\ref{tab:tenth-decay}.  For Rotor 67, the prescribed-motion calculation uses the mesh R1, starting solution, time step and 160 pseudo-time iterations of the coupled run and gives $\varphi=-26.46^\circ$, compared with $-26.37^\circ$ in the coupled run.  Prediction error: predicted minus measured, as a percentage of $\zeta_a$ (absolute) and of the measured error (relative; negative: size understated).}
  \label{tab:apriori}
  \setlength{\tabcolsep}{5pt}
  \begin{tabular}{lrrrrr}
    \toprule
    & & \multicolumn{2}{c}{Staggered $\varepsilon_\zeta$ (\%)} & \multicolumn{2}{c}{Prediction error} \\
    \cmidrule(lr){3-4}\cmidrule(lr){5-6}
    Case & IBPA & measured & predicted & absolute (\% of $\zeta_a$) & relative (\%) \\
    \midrule
    10th SC torsion & $90^\circ$ & 27.7 & 28.5 & $+0.8$ & $+3$ \\
     & $180^\circ$ & 13.0 & 13.3 & $+0.3$ & $+2$ \\
     & $0^\circ$ & 13.0 & 13.1 & $+0.1$ & $+1$ \\
     & $-90^\circ$ & 7.4 & 7.7 & $+0.3$ & $+4$ \\
    \addlinespace
    11th SC bending & $0^\circ$ & 7.7 & 7.7 & 0.0 & 0 \\
     & $45^\circ$ & $-1.1$ & $-1.2$ & 0.0 & $+3$ \\
     & $90^\circ$ & $-7.7$ & $-7.8$ & $-0.1$ & $+1$ \\
     & $-45^\circ$ & $-8.4$ & $-8.6$ & $-0.2$ & $+2$ \\
     & $135^\circ$ & $-10.7$ & $-10.7$ & 0.0 & 0 \\
     & $180^\circ$ & $-12.2$ & $-12.2$ & 0.0 & 0 \\
     & $-135^\circ$ & $-12.4$ & $-12.4$ & 0.0 & 0 \\
     & $-90^\circ$ & $-12.3$ & $-12.5$ & $-0.2$ & $+1$ \\
    \addlinespace
    Rotor 67 flap & $0^\circ$ & 19.1 & 19.2 & $+0.1$ & $+1$ \\
    \bottomrule
  \end{tabular}
\end{table}

\begin{figure}[t]
  \centering
  \includegraphics{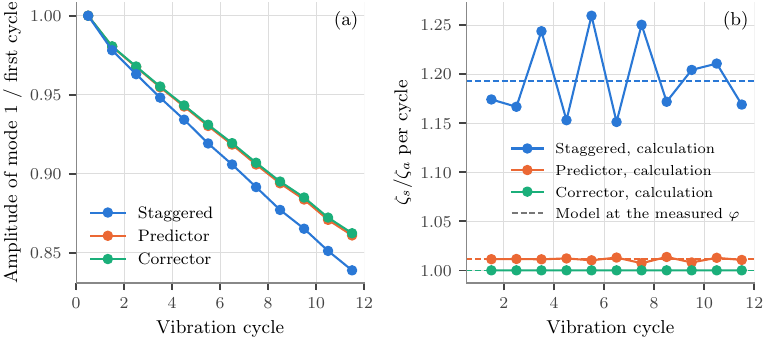}
  \caption{Free decay of the Rotor 67 first mode, $N=64$: (a) amplitude per cycle relative to the first and (b) $\zeta_s/\zeta_a$ per cycle.  The model lines follow Eq.~\eqref{M-eq:damping-error} at the measured $\varphi$.}
  \label{fig:r67-history}
\end{figure}

For the Rotor~67 flap mode at $N=64$, the staggered error is about sixteen times the change in aerodynamic damping when the time step is halved (Table~\ref{tab:rotor67}).  A non-growing force oscillation at about 1.56 times the vibration frequency has about \SI{14}{\percent} of the amplitude of the vibration-induced force.  It gives the staggered damping ratio $\zeta_s/\zeta_a$ a beat period of about two cycles, with values from 1.15 to 1.26 and a mean of 1.20 (Fig.~\ref{fig:r67-history}).  The vibration amplitude drops by \SI{16}{\percent} in eleven cycles, compared with \SI{14}{\percent} for the corrector.  Over windows of at least three cycles, the measured staggered error ranges from 18.1 to \SI{21.0}{\percent}.  This spread exceeds the difference between the mean error and the analytical prediction.

\begin{table}
  \centering
  \small
  \caption{Free decay of the Rotor 67 first mode, 160 pseudo-time iterations: force phase, aerodynamic damping and damping error $\varepsilon_\zeta$ (\%), measured and from Eq.~\eqref{M-eq:damping-error} at the measured $\varphi$.}
  \label{tab:rotor67}
  \setlength{\tabcolsep}{4pt}
  \begin{tabular}{rrrrrrrr}
    \toprule
    & & & \multicolumn{2}{c}{Staggered} & \multicolumn{2}{c}{Predictor} & Corrector \\
    \cmidrule(lr){4-5}\cmidrule(lr){6-7}
    $N$ & $\varphi$ & $\zeta_a\times10^3$ & meas. & model & meas. & model & meas. \\
    \midrule
    32  & $-27.1^\circ$ & 2.027 & 36.7 & 36.3 & 5.08 & 5.23 & $5\times10^{-4}$ \\
    64  & $-26.4^\circ$ & 2.031 & 19.1 & 19.3 & 1.13 & 1.15 & $-4\times10^{-5}$ \\
    128 & $-25.8^\circ$ & 2.006 & 9.9  & 10.0 & 0.27 & 0.27 & $-6\times10^{-5}$ \\
    \bottomrule
  \end{tabular}
\end{table}

Table~\ref{tab:tenth-decay} compares the errors of compressor torsion at $k=0.5$ with Eq.~\eqref{M-eq:damping-error} at the force phase of each coupled run, and Table~\ref{tab:apriori} gives the errors predicted from the prescribed-motion phase.  With the coupled phase, the measured staggered and predictor errors agree with the model to within \SI{0.4}{\percent} and \SI{0.08}{\percent} of the aerodynamic damping.  At $\mathrm{IBPA}=0^\circ$, the force phase contains the boundary reflections, so the measured and the predicted errors include them alike.

\begin{table}
  \centering
  \small
  \caption{Free decay of the torsion mode of the 10th Standard Configuration on mesh C1, $N=64$: force phase, aerodynamic damping and damping error $\varepsilon_\zeta$ (\%), measured and from Eq.~\eqref{M-eq:damping-error} at the measured $\varphi$.  Prescribed: force phase of the prescribed-motion IBPA sweep (Section~\ref{supp:runs}), used in Table~\ref{tab:apriori}.}
  \label{tab:tenth-decay}
  \setlength{\tabcolsep}{4pt}
  \begin{tabular}{rrrrrrrrr}
    \toprule
    & \multicolumn{2}{c}{$\varphi$} & & \multicolumn{2}{c}{Staggered} & \multicolumn{2}{c}{Predictor} & Corrector \\
    \cmidrule(lr){2-3}\cmidrule(lr){5-6}\cmidrule(lr){7-8}
    IBPA & coupled & prescr. & $\zeta_a\times10^3$ & meas. & model & meas. & model & meas. \\
    \midrule
    $90^\circ$ & $-18.9^\circ$ & $-18.7^\circ$ & 6.033 & 27.7 & 28.1 & 1.15 & 1.23 & $3\times10^{-5}$ \\
    $180^\circ$ & $-36.3^\circ$ & $-35.5^\circ$ & 13.028 & 13.0 & 12.8 & 1.01 & 1.09 & $1\times10^{-5}$ \\
    $0^\circ$ & $-36.3^\circ$ & $-35.8^\circ$ & 5.583 & 13.0 & 12.8 & 1.06 & 1.09 & $2\times10^{-6}$ \\
    $-90^\circ$ & $-51.0^\circ$ & $-50.1^\circ$ & 13.027 & 7.4 & 7.4 & 0.99 & 1.04 & $6\times10^{-6}$ \\
    \bottomrule
  \end{tabular}
\end{table}

\FloatBarrier
\section{Flutter and forced-response checks}
\label{supp:flutter}

This section gives the checks behind the flutter and forced-response results of Section~\ref{M-sec:reversal}.

\paragraph{Compressor torsion}
Corrector calculations were run at $\mathrm{IBPA}=90^\circ$, $-90^\circ$ and $180^\circ$, where the pressure waves remain cut off, with the structural reduced frequency $k_s$, the value for $r=1$, set to 0.4, 0.3, 0.2, 0.15 and 0.1.  At $0^\circ$ the plane wave is cut on at every frequency.  At $90^\circ$ the mode is stable down to $k_s=0.2$ and unstable below, and linear interpolation places the boundary of the corrector calculations at $k=0.1668$, 0.1673 and 0.1674 with 64, 128 and 256 steps per structural period.  At $-90^\circ$ the mode is strongly damped, with $\zeta=0.14$ to 0.18 at $k_s=0.175$ to 0.19.  The $+90^\circ$ wave that the start of these calculations also excites is separated by fitting $q_c+\mathrm{i}q_s$ with two damped complex exponentials, which reproduces the damping of the $+90^\circ$ calculations to within $1.5\times10^{-4}$.  At $180^\circ$ the in-phase force cancels most of the structural stiffness, and the mode becomes unstable below $k_s=0.13$ at a quarter of the structural frequency or less, so this angle gives no flutter boundary near the structural frequency.

At the low frequencies of Table~\ref{tab:torsion-flutter}, aerodynamic stiffness lowers the vibration frequency to as little as $r=0.79$ times the structural frequency, so the 64 steps per structural period give 77 to 81 steps per vibration cycle.  At the measured vibration frequency, the mean modal energy is $\tfrac14 K_i|\hat q|^2(1+r^2)$, which is used in Eqs.~\eqref{M-eq:aero-damping}, \eqref{M-eq:damping-shift} and~\eqref{M-eq:shift-exact}.  The in-phase aerodynamic force is large ($\chi=0.31$ to 0.37), so the band of damping that can be masked extends beyond the four frequencies tested.  At $k=0.168$ ($k_s=0.200$), the corrector is weakly stable with $\zeta_a=+0.58\times10^{-3}$ and $\varphi=-0.2^\circ$.

For these travelling waves, aligning the averaging window with whole vibration cycles instead of structural periods changes $\zeta_s$ by less than $3\times10^{-5}$, because the modal energies of the two coordinates sum to a value that is constant within a cycle.

The harmonic stability reference takes the complex aerodynamic influence coefficient $\mathcal A(k)=\hat Q/\hat q$ from seven prescribed-motion calculations and solves Eq.~\eqref{M-eq:pk} as in the p--k method~\citep{Hassig1971}, which is most reliable near neutral stability~\citep{Heeg2000}.  These calculations run six cycles with 200 steps per cycle and 320 pseudo-time iterations, and the real and imaginary parts of $\mathcal{A}$, fitted over the last three cycles, are interpolated linearly in $k$.  The neutral frequency of the reference, $k=0.1672$, changes by less than $10^{-4}$ with cubic interpolation, other fit windows or a doubled time step, and the reference reproduces the frequency ratios of the coupled calculations to within 0.001.  With the staggered $H$, the analysis predicts decay at the four fluttering frequencies, as the staggered calculations show.  Evaluated with the frequency, force amplitude and phase of the analysis, Eq.~\eqref{M-eq:shift-exact} reproduces the measured staggered shifts to within \SI{0.5}{\percent} at these frequencies and at $k_s=0.200$.  The coupled corrector damping at $k_s=0.195$ is $-1.89$, $-2.08$ and $-2.08\times10^{-3}$ with 64, 128 and 256 steps per structural period, against $-1.99\times10^{-3}$ from the reference, and at $k_s=0.200$ it is $+0.58$, $+0.39$ and $+0.38\times10^{-3}$, against $+0.40\times10^{-3}$.  The difference at $N=64$ is about \SI{1.4}{\percent} of the staggered shift.

Near the boundary, Table~\ref{tab:torsion-flutter} compares the normalized shift $\delta$, which the model reproduces to within $10^{-4}$.  The work of the in-phase force in a growing or decaying mode, $(1-r^2)/(1+r^2)$ times the damping inferred from the motion, accounts for 83 to \SI{88}{\percent} of the difference between the staggered and corrector fluid-work damping there.  In the other cases $r\geq0.98$, and $\zeta_a$ differs between the schemes by at most \SI{0.61}{\percent}.

The cells of the refined torsion mesh C2 are 1.6 to 1.7 times smaller than those of C1 within 0.1 chords of the blade and 1.4 times smaller beyond 0.3 chords, measured by the median square root of the cell area.  Its prescribed calculations use 320 pseudo-time iterations, which converge the damping at $k=0.165$ to about $10^{-5}$, and the neutral frequency is interpolated from $\mathrm{Im}\,\mathcal{A}$ at $k=0.165$ and 0.170.  At $k=0.165$ the force on C2 is \SI{2.5}{\percent} larger and leads the motion by $0.03^\circ$ less, and the neutral frequency moves by \SI{0.2}{\percent}.

\paragraph{Rigid turbine modes}
Chord-normal translation at $\mathrm{IBPA}=0^\circ$ remains stable over reduced frequencies 0.12 to 0.49, so the masking test shifts the torsion axis (Section~\ref{M-sec:torsion-flutter}).  All rigid modes have the frequency and unit modal mass of Section~\ref{M-sec:decay}, a rotation has unit displacement one chord from its axis, and blade displacements reach \SI{1.2}{\percent} of the chord.  An axis on the chord line, $s$ chords downstream of mid-chord, moves mid-chord normal to the chord by $s$ chords per radian.

\begin{figure}[t]
  \centering
  \includegraphics{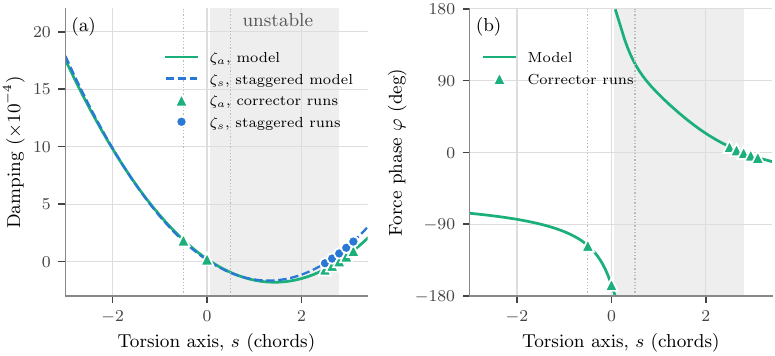}
  \caption{Torsion of the cascade section about an axis $s$ chords from mid-chord, $\mathrm{IBPA}=0^\circ$, $N=64$: (a) aerodynamic damping and staggered damping inferred from the blade motion, and (b) force phase.  The model curves use the aerodynamic influence matrix.  Shading marks the unstable range and dotted lines the blade edges.}
  \label{fig:coupling-modemap}
\end{figure}

Translations along and normal to the chord and rotation about mid-chord span the rigid motions of the section.  For small amplitudes the generalized force of a rigid mode is a quadratic form in these three coefficients, set by the symmetric part of the aerodynamic influence matrix.  Fitted to six corrector runs, this form predicts a seventh, rotation about the leading edge, to within \SI{0.01}{\percent}, and fitted to all twelve corrector runs it reproduces each to within $1.8\times10^{-7}$ in damping.  The unstable region extends from $s=0.07$ to 2.78 chords downstream of mid-chord (Fig.~\ref{fig:coupling-modemap}).  The force is nearly in phase with the displacement near the downstream boundary and nearly in antiphase near the upstream boundary, where its small amplitude gives a negligible shift.

The free decays in Fig.~\ref{M-fig:coupling-flutter} test five axes near the downstream boundary.  At $s=2.80$ the force lags the motion by $0.4^\circ$ and the mode barely decays.  At $s=2.56$ the force leads the displacement by one time step ($5.6^\circ$), as predicted for the edge of the masked interval, and at $s=2.50$ it leads by $7.1^\circ$, so the staggered calculation flutters as well.  In every run, the staggered shift agrees to within \SI{0.6}{\percent} with the estimate obtained by applying $H$ to the computed force, and the fluid-work damping differs from the corrector damping by at most $4.6\times10^{-7}$.  These runs use the original inlet and exit, and the model uses the force phase of the same runs, so any reflection enters the measured and the predicted shift alike.

\paragraph{Forced response}
The prescribed generalized force $F\cos\omega t$ is applied at the end of every step for all three schemes, and the amplitude is evaluated over the last ten forcing periods.  Over the ten periods before, the amplitude differs by at most \SI{0.11}{\percent} in the compressor and \SI{1.8}{\percent} in the turbine, whose lightly damped mode sheds its start-up transient more slowly.  At \SI{215.2}{Hz}, the sampled frequency nearest the turbine resonance, the ratio of the staggered to the corrector amplitude is 1.121 over the earlier window and 1.126 over the final one, consistent with the increase of about \SI{13}{\percent} reported in Section~\ref{M-sec:forced}.

Equation~\eqref{M-eq:forced-prediction} takes $\mathcal A$ constant over the forcing band and uses no coupled calculation.  For the compressor, $\mathcal A$ is that of the prescribed torsion at \SI{18.92}{Hz} of Section~\ref{M-sec:tenth} on mesh C1, $|\mathcal A|=2171$ at $\varphi=-35.9^\circ$, and for the turbine that of the prescribed bending at \SI{211.8}{Hz} with the mesh, starting solution and time step of the coupled runs (Section~\ref{M-sec:prediction}), $|\mathcal A|=8062$ at $\varphi=-140.1^\circ$.  The prediction neglects the variation of $\mathcal A$ over the band, up to \SI{1.5}{\percent} in magnitude and $2.6^\circ$ in phase in the compressor, and the Newmark discretization of the structure, two approximations that affect the three schemes alike.  The prediction reproduces the amplitudes to within \SI{2.0}{\percent} in the compressor and \SI{3.9}{\percent} in the turbine, and the phase lag to within $1.5^\circ$ and $3.7^\circ$.  With $\mathcal A$ and the response taken instead from the corrector calculation at each frequency, $\hat q=F/[F/\hat q_{\mathrm{corr}}+(1-H)\mathcal A]$ reproduces the staggered and predictor amplitudes to within \SI{0.1}{\percent} in the compressor and \SI{0.7}{\percent} in the turbine.  At \SI{18.35}{Hz}, nearest the compressor resonance, 160 iterations instead of 40 raise the corrector amplitude by \SI{3.7}{\percent}, while this relation changes the staggered-to-corrector amplitude ratio only from 0.893 to 0.890, against 0.894 measured.  The \SI{11}{\percent} reduction of Section~\ref{M-sec:forced} therefore does not depend on the inner convergence.

\FloatBarrier
\section{Inlet and exit reflections}
\label{supp:reflection}

This section gives the boundary study summarized in Section~\ref{M-sec:reflection}.

\paragraph{Boundary distance}
Within the cut-on range of Eq.~\eqref{M-eq:compressor-cut-on}, the inlet and exit can reflect pressure waves back to the blade and change the work per cycle.  The extended meshes of Fig.~\ref{M-fig:domains} keep every cell of the one-chord passage and append structured rows of hexahedra to the inlet and exit faces, matching the axial spacing at each join and increasing it towards the boundaries.  The 15-chord meshes contain \num{29160} cells for the compressor and \num{26912} for the turbine.  The compressor extension starts from the coarse mesh C0, which suffices because the model uses the force phase of each run, and the C0 phases lie within $2.1^\circ$ of those on C1 (Section~\ref{supp:runs}).

\begin{table}[htbp]
  \centering
  \small
  \caption{Prescribed-motion damping coefficient $\Xi$ of the 10th Standard Configuration at $\mathrm{IBPA}=0^\circ$ with the inlet and exit at a distance $L/c$ from the blade, original boundary conditions, $N=200$.  Extended: all original cells retained.  Finer: refined axial spacing in the outer region.  RPMTurbo: reference with non-reflecting boundaries.}
  \label{tab:tenth-domain}
  \begin{tabular}{rlrr}
    \toprule
    $L/c$ & Mesh & Torsion & Bending \\
    \midrule
    1  & Original          & 0.324 & 0.521 \\
    5  & Extended          & 0.523 & 1.370 \\
    10 & Extended          & 0.258 & 0.516 \\
    10 & Extended, finer   & 0.262 & 0.504 \\
    15 & Extended          & 0.288 & 0.473 \\
    \midrule
    \multicolumn{2}{l}{RPMTurbo~\citep{RPMTurboSC10}} & 0.200 & 0.791 \\
    \bottomrule
  \end{tabular}
\end{table}

\begin{table}[htbp]
  \centering
  \small
  \caption{As Table~\ref{tab:tenth-domain}, for the 11th Standard Configuration.}
  \label{tab:eleventh-domain}
  \begin{tabular}{rlrr}
    \toprule
    $L/c$ & Mesh & Torsion & Bending \\
    \midrule
    1  & Original        & 0.326    & 1.434 \\
    5  & Extended        & $-1.030$ & 3.179 \\
    10 & Extended        & 0.670    & 1.576 \\
    10 & Extended, finer & 0.659    & 1.561 \\
    15 & Extended        & $-0.848$ & 3.323 \\
    \bottomrule
  \end{tabular}
\end{table}

With the original boundaries, the damping does not converge with distance (Tables~\ref{tab:tenth-domain} and~\ref{tab:eleventh-domain}).  In the turbine, the torsion damping changes sign at each successive distance, and the bending damping alternates between about 1.4 and 3.3.  At ten chords, a finer axial spacing in the outer rows changes $\Xi$ by at most 0.012 in the compressor and 0.015 in the turbine, so the variation comes from the boundaries rather than from the outer mesh.

\paragraph{Non-reflecting boundaries}
On the 15-chord meshes C3 and T3, the original boundaries are compared with the one-dimensional non-reflecting condition of Giles~\citep{Giles1990}, applied locally at each boundary face and linearized about the original steady solution.  At each face the incoming acoustic characteristic is fixed at its value in the original steady solution, and the outgoing characteristic is taken from the interior.  The condition is exact for plane acoustic waves at normal incidence, the wave that reaches the boundaries at $\mathrm{IBPA}=0^\circ$.  The non-reflecting condition changes the steady midspan surface isentropic Mach number by at most $1.7\times10^{-5}$ in the compressor and $6.4\times10^{-4}$ in the turbine, and the steady mass flow by less than $1.6\times10^{-7}$.

At $\mathrm{IBPA}=0^\circ$, bending and torsion were prescribed at 200 steps per cycle, at \SI{18.92}{Hz} in the compressor and \SI{211.8}{Hz} in the turbine.  Pressure and axial velocity, averaged over the pitch and span at planes eight chords upstream and downstream of the blade, were fitted at the vibration frequency over the last eight cycles.  With positive $x$ downstream, the downstream and upstream waves have amplitudes $(\hat p\pm\bar\rho\bar a\hat u_x)/2$, with the local mean density $\bar\rho$ and sound speed $\bar a$.  The reflection ratio $R$ is the amplitude of the wave returning to the blade divided by that of the outgoing wave.

\begin{table}[htbp]
  \centering
  \small
  \caption{Reflection of the pitch-averaged wave at the vibration frequency and prescribed-motion damping at $\mathrm{IBPA}=0^\circ$ on the 15-chord meshes.  Columns compare the original and non-reflecting boundaries.  The damping coefficient $\Xi$ of Eq.~\eqref{M-eq:damping-coefficient} is evaluated as in Section~\ref{supp:runs} over the final two cycles.}
  \label{tab:reflection-control}
  \begin{tabular}{@{}l rr rr rr@{}}
    \toprule
    & \multicolumn{2}{c}{Inlet $R$ (\%)} & \multicolumn{2}{c}{Exit $R$ (\%)} & \multicolumn{2}{c}{$\Xi$} \\
    \cmidrule(lr){2-3}\cmidrule(lr){4-5}\cmidrule(l){6-7}
    Case & Original & Non-refl. & Original & Non-refl. & Original & Non-refl. \\
    \midrule
    10th, torsion & 9.55 & 0.0086 & 97.67 & 0.0096 & $+0.288$ & $+0.208$ \\
    10th, bending & 9.56 & 0.0127 & 97.95 & 0.0075 & $+0.473$ & $+0.779$ \\
    11th, torsion & 36.96$^{a}$ & 0.0325 & 96.74$^{a}$ & 0.0001 & $-0.848$ & $+0.192$ \\
    11th, bending & 36.96$^{a}$ & 0.0176 & 97.03$^{a}$ & 0.0144 & $+3.323$ & $+2.333$ \\
    \bottomrule
  \end{tabular}\\[2pt]
  {\footnotesize $^{a}$Measured on the 15-chord extension of the finer passage mesh T2.  The reflection ratio is a property of the boundary condition and the mean flow at the boundary, as the equal values for torsion and bending show.}
\end{table}

With the original exit condition, the returning pressure amplitude exceeds \SI{96}{\percent} of the outgoing amplitude in all four cases (Table~\ref{tab:reflection-control}).  With the non-reflecting condition, $R$ is below \SI{0.09}{\percent} at five and eight chords on either side.  An independent fit to pressure alone at 5, 8, 12 and 14 chords on each side gives $R<\SI{0.23}{\percent}$ and reproduces the measured axial-velocity harmonic to within \SI{1.3}{\percent}.

Each coupled run of Table~\ref{tab:reflection-shift} covers 48 structural periods at 64 steps per period, without structural damping, with 40 pseudo-time iterations of ten Jacobi sweeps.  Equation~\eqref{M-eq:measured-damping} is evaluated over the last eight vibration cycles, identified from downward zero crossings of the displacement, and the model uses the measured force amplitude, phase and vibration frequency with the factor $S(\theta)$.  In all coupled turbine torsion runs, including those of Table~\ref{tab:spurious}, $R$ remains below \SI{0.01}{\percent} eight chords from the blade.

\begin{table}[htbp]
  \centering
  \small
  \caption{Coupling-induced damping shift $10^6(\zeta_s-\zeta_a)$ with non-reflecting boundaries on the 15-chord meshes C3 and T3, and, in the last row, on the 15-chord extension of the finer turbine mesh T2.  The harmonic model gives zero shift for the modal corrector.}
  \label{tab:reflection-shift}
  \begin{tabular}{@{}l rr rr r@{}}
    \toprule
    & \multicolumn{2}{c}{Staggered} & \multicolumn{2}{c}{Predictor} & Corrector \\
    \cmidrule(lr){2-3}\cmidrule(lr){4-5}\cmidrule(l){6-6}
    Case & Measured & Model & Measured & Model & Measured \\
    \midrule
    10th, torsion & $+769.8$ & $+766.5$ & $+41.19$ & $+41.76$ & $+0.00065$ \\
    10th, bending & $+492.0$ & $+447.8$ & $+132.3$ & $+132.8$ & $+0.935$ \\
    11th, torsion & $-10.065$ & $-10.074$ & $-0.0250$ & $-0.0179$ & $-0.00012$ \\
    11th, bending & $+0.242$ & $+0.252$ & $+1.448$ & $+1.464$ & $+0.00003$ \\
    11th, torsion, T2 & $-8.841$ & $-8.849$ & $-0.0035$ & $-0.0026$ & $-0.00031$ \\
    \bottomrule
  \end{tabular}
\end{table}

The largest difference between measurement and model occurs for staggered compressor bending, whose displacement amplitude halves over the measurement window.  Evaluating the discrete load work with a fitted exponentially decaying oscillation instead of a constant amplitude gives $484.5\times10^{-6}$, against $447.8\times10^{-6}$ for the constant-amplitude model and $492.0\times10^{-6}$ measured.  The two other departures from the model in Table~\ref{tab:reflection-shift}, the corrector shift in compressor bending and the predictor shift in turbine torsion, are below \SI{0.3}{\percent} of the staggered shift of the same case.

On the extension of the finer mesh T2 with the original boundaries, the fluid does not damp turbine torsion ($\zeta_a=-4.35\times10^{-5}$), and the measured staggered shift, $-3.825\times10^{-6}$, agrees with the prediction, $-3.834\times10^{-6}$.  With the non-reflecting boundaries, the shift is 2.3 times larger and again agrees with the model (Table~\ref{tab:reflection-shift}).

The spurious flutter of Section~\ref{M-sec:flutter} was computed on mesh T3 with 160 iterations, at $N=64$ and 40, with staggered coupling and the corrector (Table~\ref{tab:spurious}).  The non-reflecting boundaries are required for this test, because with the original boundaries the fluid does not damp the mode ($\zeta_a=-5.7\times10^{-5}$) and there is no stable mode for staggering to destabilize.  A corrector calculation with 320 iterations at $N=64$ changes the damping by a further \SI{0.9}{\percent} and the force phase by $0.07^\circ$.  The prescribed force phase on T3, fitted over the last two, four and eight cycles, is $-172.78^\circ$ to $-172.84^\circ$, so the predicted transition lies between 49.9 and 50.2 steps per cycle.  On the 15-chord extension of the finer mesh T2, the same fit gives $-170.6^\circ$ and a transition near 38 steps, so the threshold follows from the force phase on the mesh of the coupled calculation.

\begin{table}[htbp]
  \centering
  \small
  \caption{Turbine torsion about mid-chord at $\mathrm{IBPA}=0^\circ$ on the 15-chord mesh T3 with non-reflecting boundaries and 160 pseudo-time iterations: force phase, aerodynamic damping $\zeta_a$, damping from the blade motion $\zeta_s$, and coupling-induced shift $\zeta_s-\zeta_a$, measured and from Eq.~\eqref{M-eq:shift-exact}.  Damping in units of $10^{-6}$.}
  \label{tab:spurious}
  \begin{tabular}{@{}rl rrrrr@{}}
    \toprule
    $N$ & Scheme & $\varphi$ ($^\circ$) & $\zeta_a$ & $\zeta_s$ & Shift & Model \\
    \midrule
    64 & Staggered & $-173.02$ & $12.46$ & $+2.43$ & $-10.033$ & $-10.039$ \\
    64 & Corrector & $-173.00$ & $12.49$ & $+12.49$ & $0.0006$ & $0$ \\
    40 & Staggered & $-173.27$ & $12.07$ & $-4.05$ & $-16.124$ & $-16.154$ \\
    40 & Corrector & $-173.22$ & $12.18$ & $+12.18$ & $0.0002$ & $0$ \\
    \bottomrule
  \end{tabular}
\end{table}

\FloatBarrier
\bibliographystyle{elsarticle-num}
\bibliography{references}